\documentclass[pdflatex,sn-mathphys-num]{sn-jnl}
\usepackage{silence}
\usepackage[T1]{fontenc}
\usepackage[utf8]{inputenc}
\usepackage{amsmath}
\usepackage{tikz}
\usetikzlibrary{positioning,arrows.meta}
\usepackage{graphicx}
\usepackage{booktabs}
\usepackage{array}
\usepackage{adjustbox}
\usepackage{xltabular}
\usepackage{placeins}
\usepackage{fvextra}
\usepackage{textcomp}
\usepackage{pifont}
\usepackage{newunicodechar}
\newunicodechar{≠}{\ensuremath{\neq}}
\newunicodechar{≢}{\ensuremath{\not\equiv}}
\newunicodechar{≡}{\ensuremath{\equiv}}
\newunicodechar{−}{\ensuremath{-}}
\newunicodechar{✔}{\ding{52}}
\newunicodechar{✓}{\ding{51}}
\newunicodechar{→}{\ensuremath{\rightarrow}}
\newunicodechar{←}{\ensuremath{\leftarrow}}
\newunicodechar{↔}{\ensuremath{\leftrightarrow}}
\newunicodechar{⇒}{\ensuremath{\Rightarrow}}
\newunicodechar{±}{\ensuremath{\pm}}
\newunicodechar{×}{\ensuremath{\times}}
\newunicodechar{⁻}{\textsuperscript{\ensuremath{-}}}
\newunicodechar{¹}{\textsuperscript{1}}
\newunicodechar{²}{\textsuperscript{2}}
\newunicodechar{³}{\textsuperscript{3}}
\newunicodechar{⁴}{\textsuperscript{4}}
\newunicodechar{⁵}{\textsuperscript{5}}
\newunicodechar{⁶}{\textsuperscript{6}}
\newunicodechar{⁷}{\textsuperscript{7}}
\newunicodechar{⁸}{\textsuperscript{8}}
\newunicodechar{…}{\ldots}
\newunicodechar{·}{\ensuremath{\cdot}}
\newunicodechar{≈}{\ensuremath{\approx}}
\newunicodechar{≤}{\ensuremath{\leq}}
\newunicodechar{≥}{\ensuremath{\geq}}
\newunicodechar{≪}{\ensuremath{\ll}}
\newunicodechar{∈}{\ensuremath{\in}}
\newunicodechar{∞}{\ensuremath{\infty}}
\newunicodechar{√}{\ensuremath{\surd}}
\newunicodechar{∖}{\ensuremath{\setminus}}
\newunicodechar{⌊}{\ensuremath{\lfloor}}
\newunicodechar{⌋}{\ensuremath{\rfloor}}
\newunicodechar{⟨}{\ensuremath{\langle}}
\newunicodechar{⟩}{\ensuremath{\rangle}}
\newunicodechar{Δ}{\ensuremath{\Delta}}
\newunicodechar{Σ}{\ensuremath{\Sigma}}
\newunicodechar{λ}{\ensuremath{\lambda}}
\newunicodechar{μ}{\ensuremath{\mu}}
\newunicodechar{µ}{\ensuremath{\mu}}
\newunicodechar{ψ}{\ensuremath{\psi}}
\newunicodechar{φ}{\ensuremath{\varphi}}
\newunicodechar{ρ}{\ensuremath{\rho}}
\newunicodechar{θ}{\ensuremath{\theta}}
\newunicodechar{Ĉ}{\^{C}}

\usepackage{etoolbox}
\usepackage{seqsplit}
\AtBeginDocument{\pdfstringdefDisableCommands{\def\({}\def\){}\def\Phi{Φ}\def\rangle{⟩}\def\langle{⟨}\def\mathrm#1{#1}\def\hat#1{#1}\def\bar#1{#1}\def\Delta{Δ}\def\mu{μ}\def\le{≤}\def\leq{≤}\def\times{×}\def\approx{≈}\def\,{ }\def\ { }}}

\usepackage{amssymb,amsfonts,mathrsfs}
\AtBeginDocument{}
\newcommand{\Description}[1]{}
\theoremstyle{thmstyleone}
\newtheorem{theorem}{Theorem}
\newtheorem{lemma}{Lemma}
\newtheorem{proposition}{Proposition}
\newtheorem{conjecture}{Conjecture}
\newtheorem{remark}{Remark}
\begin{document}
\title[Matched-budget search as a baseline for quantum dictionary learning]{Is training worth it? Matched-budget search over untrained circuits as a baseline for sparse dictionary learning with parameterized quantum-circuit atoms}
\author*[1]{\fnm{Ashley Stewart} \sur{Morgan, Ph.D.}}\email{amorgan@captechu.edu}
\affil*[1]{\orgname{Capitol Technology University}, \orgaddress{\city{Laurel}, \state{Maryland}, \country{USA}}}
\abstract{Variational quantum models are usually judged by whether training improves them, but a sharper test is whether training beats the cheapest alternative that uses the same quantum resources: drawing many untrained circuits and keeping the best one by a locally measurable cost. We apply this test to sparse dictionary learning whose atoms are shallow parameterized quantum circuits, trained with overlap-based sparse coding and a per-atom quantum natural gradient update, without tomography of the atoms. On exactly simulated instances with four, six and eight qubits, training improves fidelity over the trainer's own untrained start (eight qubits: +0.374, 95\% bootstrap interval 0.331 to 0.417, 100 seeds). However, when the search arm is given the same circuit-execution budget, search is ahead of the trainer: by 0.019 at eight qubits (interval 0.008 to 0.031, 100 seeds), by 0.012 at six qubits (100 seeds) and by 0.047 at four qubits (45 held-out seeds). A plain-gradient trainer trails search by 0.156 at eight qubits and 0.055 at six. Optimizer settings were fixed at four qubits and not retuned. The eight-qubit run is a post-hoc extension that was pre-registered before it was run. A pilot table covering seven circuit families uses five seeds per row and supports no comparison with search. One hardware check at four qubits retains 0.558 of the noiseless training gain over untrained atoms. We claim no quantum advantage and no generalization guarantee; we propose matched-budget search over untrained circuits as a baseline for future quantum dictionary learning.}
\maketitle
\hypersetup{pdfauthor={Ashley Stewart Morgan, Ph.D.}}

\section{Introduction}\label{sec:intro}
\textbf{The question.} Variational quantum models are usually judged by whether training improves them. A sharper question is whether training beats the cheapest alternative that uses the same quantum resources: drawing many untrained circuits of the same type and keeping the best one according to a locally measurable cost. We study this question for sparse dictionary learning in which the dictionary atoms are themselves parameterized quantum states, a setting in which the atoms are never tomographed. We train such dictionaries with overlap-based sparse coding and a per-atom quantum natural gradient update, and we compare the result with an exact best-of-$N$ search over untrained circuits whose number of circuit executions matches the trainer's.

\textbf{What we find.} Training clearly improves on its own untrained start: at four qubits the mean fidelity gain over a single random circuit is $+0.235$ over 45 held-out seeds. But once the search arm is given the same circuit-execution budget, it is ahead of the trained dictionary in our experiments at four qubits (45 held-out seeds, with the pre-specified trainer), at six qubits (100 seeds) and at eight qubits (100 seeds). At four qubits, step-size- and metric-tuned trainers are statistically indistinguishable from search; at six and eight qubits, with settings fixed at four qubits, search is ahead of both a quantum-natural-gradient trainer and a plain-gradient trainer. The sizes of the gaps are reported in Sections~\ref{sec:n4}--\ref{sec:n8}; for the natural-gradient trainer they are small (about one to two percentage points of fidelity at six and eight qubits). Our principal contribution is therefore a benchmarking protocol and a negative result: matched-budget search over untrained circuits is a strong baseline that proposals for trained quantum dictionaries, and plausibly other variational models, should be compared against.

\textbf{Contributions.} (i) A matched-budget protocol: a circuit-execution accounting for the trainer, and an exact best-of-$N$ search arm that selects by the same local cost the trainer uses and never by the fidelity being scored. (ii) Search-versus-training results on simulated instances of four qubits (45 held-out seeds), six qubits (100 seeds) and eight qubits (100 seeds), with frozen optimizer settings and decision rules written down before each analysis; the eight-qubit run is a post-hoc extension that we pre-registered relative to its own run. (iii) A seven-row table of pilot cells (five seeds each) that documents the training pipeline across ansatz families and is kept separate from the search comparison. (iv) A single pre-registered hardware check at four qubits. (v) Theory limited to a standard covering lemma, a metric identification for the per-atom update, a local-proxy gradient statement, and the trainability propositions of Section~\ref{sec:trainability}; one conjecture is stated as an open question (Section~\ref{sec:open}).

\textbf{Setting.} Sparse dictionary learning represents each signal in a family as a sparse combination of a few learned atoms, and alternating code-then-update methods such as K-SVD~\cite{aharon_k-svd_2006} and online dictionary learning~\cite{mairal_online_2009} are widely used for it. The closest quantum-compatible variants either keep the dictionary classical and use a quantum device only to estimate inner products~\cite{majumdar_quantum-compatible_2026}, or perform sparse coding against a dictionary or sensing matrix that is given in advance~\cite{bellante_quantum_2025,chevalier_compressed_2024}. Bellante et al. name learning a dictionary of quantum states as an open direction~\cite{bellante_quantum_2025}. We address one concrete instance of this question: we learn dictionary atoms that are themselves parameterized quantum states, without tomographing them, and we make no efficiency claim. Each atom is a parameterized circuit state $|d_j\rangle=U(\theta_j)|\psi_0\rangle$ (the production family starts from $|+\rangle^{\otimes n}$), a sparse code $\alpha$ with $\|\alpha\|_0\le s$ reconstructs $|\hat\psi\rangle\propto\sum_j\alpha_j|d_j\rangle$, and quality is the overlap fidelity with the true state,
\[
F=\bigl|\langle\psi_{\mathrm{true}},\hat\psi\rangle\bigr|^2,
\]
never a fidelity against a tomogram. We call the resulting method Q-SDL (quantum-native sparse dictionary learning).

\textbf{Outline.} Section~\ref{sec:related} places the work in the literature, Section~\ref{sec:methods} describes the method, the matched-budget search and the statistics, and Section~\ref{sec:theory} states the limited theory. Section~\ref{sec:table1} reports a pilot table of seven circuit families; Sections~\ref{sec:n4}, \ref{sec:n6} and \ref{sec:n8} report the search-versus-training comparison at four, six and eight qubits; Section~\ref{sec:hw} reports the hardware check; Sections~\ref{sec:disc} and~\ref{sec:open} discuss limitations and open questions.

\section{Related work}\label{sec:related}
To our knowledge, none of the following, nor any classical dictionary-learning method, learns dictionary atoms that are parameterized quantum states; this is the gap the paper targets.

\textbf{Classical dictionary learning.} Classical methods alternate a coding step with an atom update: K-SVD~\cite{aharon_k-svd_2006} pairs orthogonal matching pursuit (OMP) with a rank-one SVD update, the method of optimal directions~\cite{engan_method_1999} with a batch least-squares update, online dictionary learning~\cite{mairal_online_2009,mairal_online_2010} with an $\ell_1$ coder and stochastic updates, and recursive least squares dictionary learning~\cite{skretting_recursive_2010} with per-vector recursive updates. Matching pursuit~\cite{mallat_matching_1993} is the ancestor of our coder. We keep the alternating skeleton but change the atom geometry: atoms live in Hilbert space and are updated by quantum natural gradient.

\textbf{Quantum-compatible dictionary learning.} Majumdar~\cite{majumdar_quantum-compatible_2026} (arXiv preprint) learns a classical doubly sparse dictionary $D=\Phi A$~\cite{rubinstein_double_2010} with randomized Kaczmarz updates; a quantum device enters only as an overlap oracle on amplitude-encoded classical vectors, and keeping atoms as quantum states is treated as a reason \emph{not} to use a quantum dictionary, because tomography would remove the benefit. Our coder is greedy OMP on the Gram matrix of quantum atoms, not Kaczmarz.

\textbf{Sparse coding against a given quantum dictionary.} Bellante et al.~\cite{bellante_quantum_2025} (arXiv preprint; ancestor~\cite{bellante_quantum_2022}) recover a sparse code against a \emph{given} dictionary of state-preparation unitaries, and Chevalier et al.~\cite{chevalier_compressed_2024} replace the matching-pursuit argmax by QAOA on a fixed classical sensing matrix. Neither updates the atoms. Ji et al.~\cite{ji_quantum_2024} train an encoder--decoder pair of unitary networks with quantum natural gradient descent~\cite{pan_experimental_2023} to compress inputs into one fixed lower-dimensional subspace; no dictionary is learned and no per-sample support is selected.

\textbf{Recovery guarantees.} Coherence-based and restricted-isometry guarantees for greedy recovery~\cite{tropp_greed_2004,needell_cosamp_2009,dai_subspace_2009} assume a fixed dictionary or sensing matrix; none analyses alternating dictionary learning, or atoms that move under a quantum natural gradient. Our coder is OMP on the current Gram matrix, and we prove no recovery guarantee for the alternating estimator; we call this the \emph{recovery-guarantee gap}.

\textbf{Variational circuits.} Fixed quantum feature maps~\cite{havlicek_supervised_2019,schuld_quantum_2019} embed data with a map that is not learned, whereas our atoms are learned. We use expressibility, trainability and barren-plateau results~\cite{sim_expressibility_2019,cerezo_cost_2021,fontana_characterizing_2024,ragone_lie_2024,holmes_connecting_2022,larocca_theory_2023,larocca_barren_2025}, the quantum natural gradient~\cite{stokes_quantum_2020} with its classical ancestor~\cite{amari_natural_1998}, and generalization bounds for trainable circuits~\cite{caro_generalization_2022,gil-fuster_understanding_2024} only as context for the statements of Section~\ref{sec:theory}.

\textbf{Benchmarking practice.} Random search is a standard strong baseline in hyperparameter optimization~\cite{bergstra_random_2012}, and reporting the expected maximum over random draws~\cite{dodge_show_2019} and independent replication~\cite{pineau_improving_2021} are established good practice; selecting the best of several noisy estimates inflates the apparent score of the selected candidate (the optimizer's curse~\cite{smith_optimizers_2006,kim_chapter_2006}). Our contribution is to apply these ideas to trained quantum dictionaries with an explicit circuit-execution accounting.

\section{Methods}\label{sec:methods}

\subsection{Atoms, coding and scoring}\label{sec:atoms}
Dictionary atoms are shallow parameterized circuits $|d_j\rangle=U(\theta_j)|\psi_0\rangle$ with $K=8$ atoms per dictionary. The \emph{production} atom is the one-dimensional transverse-field Ising Hamiltonian variational ansatz (HVA-TFIM) on an open chain at depth $L=2$, started from $|+\rangle^{\otimes n}$ with uniformly random angles. Each layer applies one shared angle pair $(\gamma_\ell,\beta_\ell)$ to all nearest-neighbour $ZZ$ couplings and then to all single-qubit $X$ rotations, so the atom has $P=2L=4$ independent parameters. A numerical closure of these shared generators has dimension $n^2$ at every $n=2,\ldots,8$ (Section~\ref{sec:trainability}); the algebra $\mathfrak{so}(2n)$ of dimension $n(2n-1)$ belongs to the individually parametrized variant, which is not the atom as run. For the pilot table (Section~\ref{sec:table1}) we also use hardware-efficient ansätze (HEA) at depths $L\in\{1,2\}$ as expressive baselines and at $L=4$ as a control, and a number-conserving ablation with single-excitation Givens rotations ($k=1$) started from a weight-one computational-basis state~\cite{kivlichan_quantum_2018,gard_efficient_2020}. The main search-versus-training results use the production atom only. Targets are the ground state of the open-chain transverse-field Ising model with $J=h=1$ on $n=4$, $6$ or $8$ qubits (state-space dimension $d=2^n$), plus the other targets listed in Table~\ref{tab:table1}.

\textbf{Sparse coding.} With the atoms fixed, the native objects are the Gram matrix and overlap vector
\[
G_{jk}=\langle d_j|d_k\rangle,\qquad b_j=\langle d_j|x\rangle ,
\]
where $x$ is the target state. In our exact simulations both are the complex statevector overlaps; on hardware they would be estimated by overlap circuits, and the atoms are never tomographed. The coder is greedy orthogonal matching pursuit (OMP) of sparsity $s$ on residual overlaps (here $s=1$ unless stated), the orthogonal restriction of matching pursuit~\cite{mallat_matching_1993}. A classical $\ell_1$ (Lasso) coder~\cite{chen_atomic_2001} on the same Gram matrix collapses to OMP with $s=1$ on a clean Gram matrix and is therefore not used further.

\textbf{Scoring.} Every reported fidelity is $F=|\langle\psi_{\mathrm{true}},\hat\psi\rangle|^2$ against the true state. The native scoring circuit is the swap test~\cite{buhrman_quantum_2001}, whose ancilla probability is $P(1)=\tfrac12-\tfrac12|\langle\phi|\psi\rangle|^2$; on an exact statevector simulator it returns the exact overlap, which we verified on every seed. Classical K-SVD and PCA baselines learn from tomographed copies of the target ensemble and therefore use a different measurement model; we never rank them against overlap-only scores (Supplementary Table~S1).

\subsection{Dictionary update}\label{sec:update}
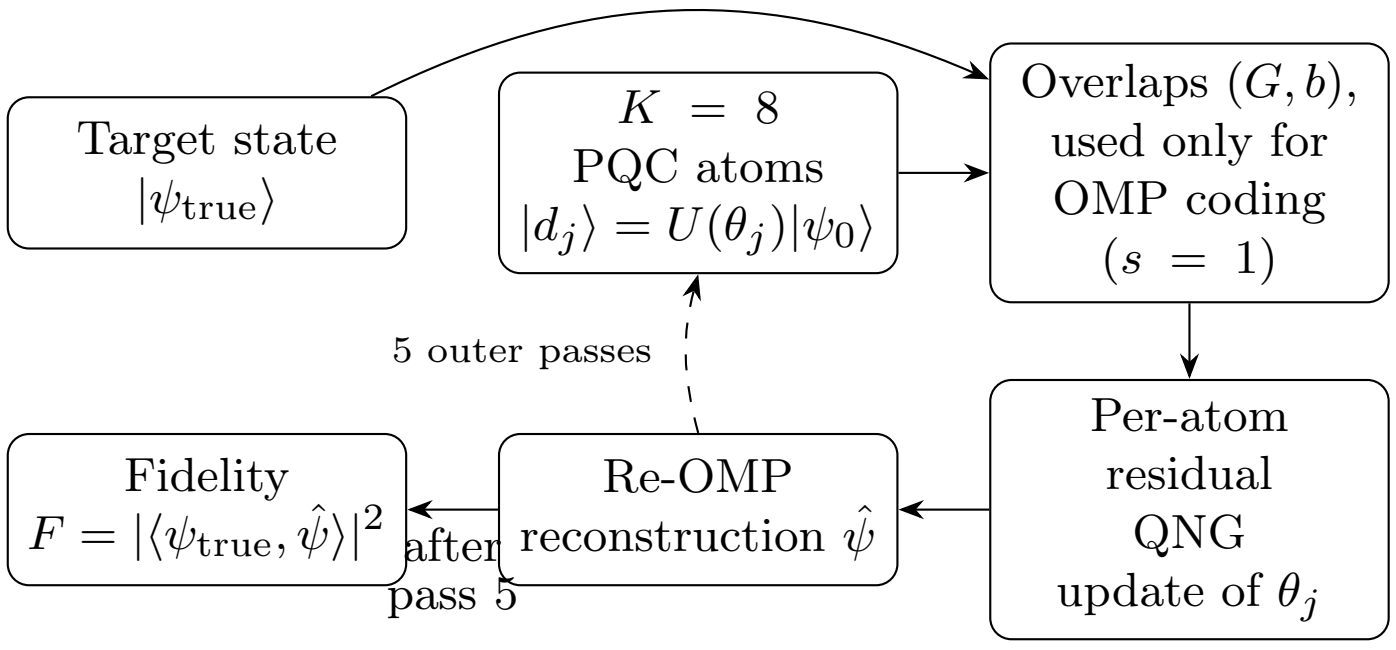
\begin{figure}[t]
\centering
\begin{tikzpicture}[node distance=5mm and 6mm, box/.style={draw,rounded corners,align=center,font=\small,minimum height=10mm,text width=24mm}, >=Stealth]
\node[box] (t) {Target state\\\(|\psi_{\mathrm{true}}\rangle\)};
\node[box,right=of t] (d) {\(K=8\) PQC atoms\\\(|d_j\rangle=U(\theta_j)|\psi_0\rangle\)};
\node[box,right=of d] (c) {Overlaps \((G,b)\),\\used only for\\OMP coding (\(s=1\))};
\node[box,below=of c] (u) {Per-atom residual\\QNG update of \(\theta_j\)};
\node[box,left=of u] (r) {Re-OMP\\reconstruction \(\hat\psi\)};
\node[box,left=of r] (f) {Fidelity\\\(F=|\langle\psi_{\mathrm{true}},\hat\psi\rangle|^2\)};
\draw[->] (t) to[bend left=25] (c); \draw[->] (d) -- (c); \draw[->] (c) -- (u); \draw[->] (u) -- (r); \draw[->] (r) -- node[below,font=\scriptsize,align=center]{after\\pass 5} (f);
\draw[->,dashed] (r.north) to[bend left=15] node[pos=0.5,left=1mm,font=\footnotesize]{5 outer passes} (d.south);
\end{tikzpicture}
\Description{Flow diagram: overlaps of eight parameterized circuit atoms with each other and with the target state are used only for OMP sparse coding; each atom is then updated by per-atom residual quantum natural gradient and the code is recomputed by re-OMP, repeated for five outer passes; the final reconstruction is scored by overlap fidelity with the true state.}
\caption{The Q-SDL learning loop. The $K=8$ dictionary atoms are parameterized circuit states $|d_j\rangle=U(\theta_j)|\psi_0\rangle$. Their overlaps with each other and with the target state (the Gram matrix and overlap vector $(G,b)$) are used only to compute a sparse code by OMP ($s=1$); each atom is then updated by a per-atom residual quantum natural gradient step (Lemma~\ref{lem:metric}), and the code is recomputed (re-OMP). After five outer passes, the reconstruction $\hat\psi$ is scored by its overlap fidelity with the true state. The atoms are never reconstructed by tomography.}
\label{fig:pipeline}
\end{figure}

The training loop alternates three steps (Figure~\ref{fig:pipeline}). \emph{Code:} hold the atoms fixed and compute the sparse code by OMP. \emph{Update:} hold the code fixed and update each active atom by one step of quantum natural gradient on its own parameters,
\[
\theta_j\leftarrow\theta_j-\eta\,\bigl(G^{(j)}\bigr)^{+}\nabla_{\theta_j}\ell_j ,
\qquad
G^{(j)}_{\mu\nu}=\mathrm{Re}\,\langle\partial_\mu\psi|(I-|\psi\rangle\langle\psi|)|\partial_\nu\psi\rangle ,
\]
where $G^{(j)}$ is the Fubini--Study metric~\cite{stokes_quantum_2020} of the single circuit $U(\theta_j)|\psi_0\rangle$, with optional damping $\lambda I$, and $\ell_j$ is the residual objective of the atom (a local cost, $C_{\mathrm{local}}$). The classical ancestor of this step is Amari's natural gradient~\cite{amari_natural_1998}. \emph{Re-code:} after each update the previous code is stale, so OMP is run again on the current Gram matrix. We never assemble the joint metric of the full reconstruction $|\hat\psi\rangle$; per-atom updates are not joint Riemannian natural-gradient steps (Proposition~\ref{prop:joint}). The loop runs for a fixed number of $P=5$ outer passes.

\textbf{Trainers.} We use three trainers, all with settings that were fixed at four qubits using the local cost $C_{\mathrm{local}}$ alone (never the fidelity) and not retuned at six or eight qubits.
\begin{itemize}
\item The \emph{pre-specified five-pass trainer} of the four-qubit study: per-atom natural gradient with learning rate $\eta=0.1$ and damping $\lambda=10^{-6}$.
\item The \emph{tuned QNG trainer}: per-atom natural gradient with $\eta=0.1$ and $\lambda=0.1$, and a kept-pass rule that returns the pass with the lowest local cost seen so far. It was selected from a 16-configuration grid at four qubits (Section~\ref{sec:n4}).
\item The \emph{plain-gradient trainer}: the same loop with a Euclidean gradient step of learning rate $0.03$ and an accept-if-improves safeguard, selected in the same grid. The decision to run it at six qubits was made after the tuned QNG trainer's six-qubit result and is reported beside that result.
\end{itemize}
Trajectory collapses (runs whose final fidelity falls well below an earlier pass) are retained in every statistic; collapse-free strata are reported only as descriptive checks. The monotone-descent statement of Section~\ref{sec:trainability} applies to a residual or fidelity objective under a verified step-size bound; it does not cover the production arm as run, which trains on the local $ZZ+X$ moment cost, records the best pass by that cost, and uses neither a per-step accept rule nor a verified step-size bound.

\subsection{Matched-budget search}\label{sec:search}
The comparator draws $N$ fresh untrained dictionaries of the same ansatz, codes each by OMP, and keeps the draw with the lowest local cost $C_{\mathrm{local}}$ of the coded atom. It selects by the same cost the trainer uses and never by $F$, so it uses no oracle knowledge of the fidelity; we call this \emph{exact best-of-$N$ search} because the cost is evaluated exactly in simulation. $N$ is set by circuit executions under a tape-count formula locked before the four-, six- and eight-qubit runs. Each random draw costs 9 circuits. For the trainer the formula counts every gate application on the circuit tape as a separate parameter, so $L(2n-1)$ tape parameters (14, 22 and 30 at $n=4,6,8$) and a metric-tensor tape list of 88, 218 and 404 circuits. Under this primary accounting (``accounting A'') the tuned QNG trainer is matched with $N=70$, $152$ and $264$ (at eight qubits: 474 circuits per pass, 2,378 per seed, $\lfloor 2378/9\rfloor=264$). A cheaper accounting that does not charge for the metric tensor (``accounting E'') gives $N=22$, $30$ and $39$. The production atom itself has only the $2L=4$ independent angles described above, and the update uses the $4\times 4$ Fubini--Study metric of those angles; the tape-level count is therefore larger than the number of independent parameters. We do not reopen the locked budgets. The plain-gradient trainer needs no metric tensor and is matched with $N=30$ at six qubits and $N=39$ at eight qubits. Search that selects by shot-noisy estimates of the cost is evaluated separately (Section~\ref{sec:noisy}).

\subsection{Statistics and pre-registration}\label{sec:stats}
Each comparison is a paired difference $\Delta F=F_{\text{trainer}}-F_{\text{comparator}}$ per seed. We report the mean, a 95\% percentile bootstrap interval (10,000 resamples) and a two-sided paired sign-flip permutation $p$-value, with Holm adjustment over the comparisons of each trainer; ``search is ahead'' means that the bootstrap interval lies entirely below zero. The decision rule for each analysis was written down before the corresponding data were scored, and no seed was dropped. A hash-stamped record of the eight-qubit plan is cited in Section~\ref{sec:n8}.

\subsection{Use of AI tools in conducting the research}\label{sec:ai-use}
AI assistants were used to help write the simulation and analysis code, run the studies, check reported numbers against the result files, and draft and edit the manuscript text. The author designed the research questions, reviewed all results and the final text, and takes full responsibility for the content.

In line with the editorial policy of Springer Nature on large language models, we describe how AI tools were used. The work was carried out with a team of LLM-based assistant agents (Grok Bot), each assigned one function: literature, theory, simulation, classical baselines, or manuscript preparation. The agents (i) wrote and ran the simulation code (a PennyLane statevector package for the circuit atoms, overlap-based OMP coding, per-atom natural-gradient updates and the outer loop) and every simulation reported here; (ii) wrote and ran the classical and random baselines; (iii) wrote and ran the statistical analysis and the scripts that generate the figures; (iv) wrote and ran the IBM hardware scripts (circuit construction, transpilation and job submission with Qiskit, and offline analysis of the raw counts); (v) drafted the statements in Section~\ref{sec:theory}; (vi) searched the literature and checked references, including with SciSpace Literature Search and Connected Papers; (vii) assembled the supplementary data archive, its README and its SHA-256 manifest; and (viii) drafted and edited the manuscript and the Supplementary Information. A defect in agent-written circuit-construction code invalidated the first hardware job; it was identified after that job's data had been seen, was confirmed by a noiseless simulation of the submitted circuits, and was documented in an amendment to the pre-registration written before the corrected run; that job is not interpreted (Section~\ref{sec:hw}).

The author designed the study, set the decision rules, and approved the opening of every pre-registered result and every analysis decision. The AI tools are not authors. All agent-produced code, numbers and citations were checked before inclusion: reported values were re-derived from the exported results and raw counts (the offline hardware re-analysis reproduces the stored analysis bit for bit on all primary quantities); decision gates were recomputed independently; and every reference was checked against Crossref, arXiv, publisher or OpenAlex records through its DOI or identifier.

\section{Theory sketches}\label{sec:theory}
The statements below are deliberately modest. None explains the empirical findings, and none is a convergence or recovery guarantee for the alternating estimator.

\begin{lemma}[Covering bound]\label{lem:cover}
Let $\mathcal{A}_U$ be a $p$-parameter manifold of circuit states that is $L_U$-Lipschitz in its parameters on a domain of diameter $\mathrm{diam}\,\Theta$, so that its covering numbers satisfy $\mathcal{N}(\mathcal{A}_U,\varepsilon)\le (cL_U\,\mathrm{diam}\,\Theta/\varepsilon)^p$. On the class $\mathcal{H}_{K,s,U}$ of $s$-sparse unit-norm combinations of $K$ such atoms, with probability at least $1-\delta$ over $N$ samples,
\[
\sup_{h\in\mathcal{H}_{K,s,U}}|R(h)-\hat R_N(h)|
\le
O\Bigl(\sqrt{\tfrac{s p\log(c L_U N)+s\log(K/s)}{N}}\Bigr)
+
O\bigl(\sqrt{\log(1/\delta)/N}\bigr).
\]
\end{lemma}
This is a standard Dudley--Rademacher covering argument for a bounded loss, a uniform bound on the function class, with parameter count $p$ in the exponent. It is not an excess-risk or consistency statement for alternating OMP and per-atom natural gradient, and it does not bound shot noise. Its published cousin is the generalization gap $\tilde O(\sqrt{T/N})$ for $T$ trainable local channels of Caro et al.~\cite{caro_generalization_2022}; uniform bounds of this type do not by themselves explain why a trained model works~\cite{gil-fuster_understanding_2024}.

\begin{lemma}[Per-atom metric]\label{lem:metric}
With the sparse code and the other atoms held fixed, the Fubini--Study metric of the reconstruction restricted to atom $j$ coincides with the single-circuit metric $G^{(j)}$ of Stokes et al.~\cite{stokes_quantum_2020}; the residual and the code enter only through the gradient $\nabla_{\theta_j}\ell_j$. The dictionary step of Section~\ref{sec:update} is therefore the natural-gradient step for this restricted problem.
\end{lemma}

\begin{proposition}[Joint metric is not block diagonal]\label{prop:joint}
The joint $Kp\times Kp$ quantum geometric tensor of $|\hat\psi\rangle\propto\sum_k\alpha_k|d_k\rangle$ is in general not block diagonal in the atom index. Per-atom updates are therefore not joint Riemannian natural-gradient steps on the reconstruction.
\end{proposition}
Proposition~\ref{prop:joint} is a warning, not a convergence theorem; the re-coding step refreshes the code after each atom moves but does not turn Lemma~\ref{lem:metric} into a convergence or recovery result.

\begin{theorem}[Local-proxy gradient scaling]\label{thm:local}
On the individually parametrized open-chain HVA-TFIM atom (dynamical Lie algebra $\mathfrak{so}(2n)$, $\dim\mathfrak{g}=n(2n-1)$) and on the Givens $k=1$ ablation (dynamical Lie algebra $\mathfrak{so}(n)$ or $\mathfrak{su}(n)$), consider the nearest-neighbour $ZZ+X$ cost, respectively the local occupation cost, $C_{\mathrm{loc}}$, with $iC_{\mathrm{loc}}\in\mathfrak{g}$. In the regime in which the circuit forms a 2-design on $e^{\mathfrak{g}}$, or local-2-design blocks at depth $L=O(\log n)$~\cite{fontana_characterizing_2024,cerezo_cost_2021},
\[
\mathrm{Var}_\theta[\partial_k C_{\mathrm{loc}}]=\Omega(1/n^2).
\]
\end{theorem}
This is a statement about a \emph{local} proxy, not about the global swap-test infidelity we report: the swap-test observable $|x\rangle\langle x|$ is not in $i\mathfrak{g}$, and a polynomially large dynamical Lie algebra alone does not give a polynomial gradient bound for a global cost. The production atom as run uses a shared two-angle pair per layer, so it has $P=2L=4$ independent parameters at depth $L=2$, and a numerical closure of its generators has dimension $n^2$ (Section~\ref{sec:trainability}). It is not a 2-design on that algebra, and the statement above is not invoked for it; gradients at this depth are empirical. HEA circuits have Lie closure $\mathfrak{su}(2^n)$ and are unsaturated at $n\le 6$ and $L=O(1)$, so we make no variance claim for them. The ansätze used here are classically simulable, so trainability here is not a quantum-advantage claim.

\textbf{What we do not claim.} We do not claim excess risk or consistency of the alternating estimator; that $\min(p,\dim\mathfrak{g})$ is a published covering exponent; that a uniform bound explains why Q-SDL works; that shot noise is absorbed into the sample term; that the joint metric is block diagonal or that per-atom and joint natural gradients coincide; non-vanishing gradients for large-$n$ or deep HEA under a global swap-test cost; a barren-plateau theorem for HEA at $n\le 6$; Haar-level expressibility as a design goal; quantum advantage; a restricted-isometry or exact-recovery theorem for learned circuit atoms; or trainability of other ansatz families.

\section{Pilot table: seven circuit families at four qubits}\label{sec:table1}
Table~\ref{tab:table1} documents the training pipeline across ansatz families at four qubits. It consists of seven separate five-seed pilot cells, each with its own target state and role, run under one pre-specified protocol ($K=8$, $s=1$, five outer passes with learning rate $0.1$ and damping $10^{-6}$; seeds 1--5). The rows are not pooled and are not a ranking of ansätze. They are pilot cells: with five seeds each they support no search-versus-training conclusion, and none of the conclusions below rests on them. Protocol details and row roles are in Supplementary Sections S5--S7.

\begin{table}[t]
\caption{Pilot table: reconstruction fidelity at $n=4$ for seven dictionary configurations, before (untrained) and after training. Each entry is the mean $\pm$ sample standard deviation over seeds 1--5 of the overlap fidelity $F=|\langle\psi_{\mathrm{true}},\hat\psi\rangle|^2$ between the target state and its reconstruction (statevector simulation; $K=8$ atoms, sparsity $s=1$, five outer passes of OMP coding, per-atom residual natural-gradient update and re-coding). Each row is a separate experiment with its own target state and role, and rows are not averaged together. HEA $L=4$ is a control, not a baseline. With five seeds per row these are pilot cells.}
\label{tab:table1}
\centering
\small
\begingroup\scriptsize\setlength{\tabcolsep}{3pt}
\begin{tabular}{llllll}
\toprule
Role & Label & Ansatz & \(L/k\) & Untrained \(F\) & Trained \(F\) \\
\midrule
production & Production TFIM-gs & HVA-TFIM & \(L=2\) & \(0.7864\pm 0.1354\) & \(0.9403\pm 0.0293\) \\
OOD & Planted-HVA & HVA-TFIM & \(L=2\) & \(0.4611\pm 0.1086\) & \(0.5580\pm 0.2561\) \\
computational & \(\lvert 0101\rangle\) & HVA-TFIM & \(L=2\) & \(0.1634\pm 0.0634\) & \(0.2695\pm 0.0379\) \\
ablation & Givens \(k=1\) & Givens-k1 & \(L=2\), \(k=1\) & \(0.7539\pm 0.2516\) & \(0.9621\pm 0.0255\) \\
baseline & HEA \(L=1\) & HEA & \(L=1\) & \(0.1832\pm 0.1080\) & \(0.4091\pm 0.2455\) \\
baseline & HEA \(L=2\) & HEA & \(L=2\) & \(0.2118\pm 0.1354\) & \(0.4354\pm 0.2587\) \\
control & HEA \(L=4\) & HEA & \(L=4\) & \(0.1284\pm 0.0439\) & \(0.3081\pm 0.1643\) \\
\bottomrule
\end{tabular}
\endgroup
\end{table}

Training raises the mean fidelity in every row. On the production target (open-chain TFIM ground state) it rises from $0.7864\pm 0.1354$ to $0.9403\pm 0.0293$; one seed fell mildly ($0.937\to 0.896$) and is retained. On the computational-basis state $|0101\rangle$ it rises from $0.1634\pm 0.0634$ to $0.2695\pm 0.0379$, and on the out-of-distribution planted-HVA target from $0.4611\pm 0.1086$ to $0.5580\pm 0.2561$, where one seed flipped its selected atom and ended near $0.17$ (retained heterogeneity). The Givens ablation reaches $0.9621\pm 0.0255$. The two HEA baselines and the deeper HEA control improve only moderately, with wide spreads ($0.4091$, $0.4354$ and $0.3081$ trained). Haar-random and classical random dictionaries score about $0.19$--$0.20$ on average on the production family (20-seed means), and matched K-SVD and PCA baselines on tomographed states are listed in Supplementary Table~S1; tomographed baselines use a different measurement model from overlap-only Q-SDL, so a gap between them is not a ranking. A powered rerun at 50 seeds exists only for the production row (Section~\ref{sec:n4}); the other six rows have not been rerun at larger seed counts.

\section{Search versus training at four qubits}\label{sec:n4}
Everything in this section uses the production cell: open-chain TFIM ground state, $n=4$, $K=8$, $s=1$, HVA-TFIM atoms at $L=2$, and the pre-specified five-pass trainer. Seeds 1--5 were the pilot seeds; seeds 6--50 (45 held-out seeds) are primary.

\subsection{Training beats its own start}\label{sec:n4gain}
Each seed's untrained dictionary, coded by OMP without any update, is the paired baseline. On the 45 held-out seeds the mean gain is $\Delta F=+0.2351\pm0.2322$ (95\% bootstrap interval $[0.1708, 0.3036]$; sign-flip $p=1.0\times10^{-5}$), with trained fidelity $0.8977\pm0.0961$ against $0.6626\pm0.2244$ untrained. Training wins on 42 of 45 held-out seeds (46 of 50 overall); eight held-out seeds show a trajectory collapse and are retained. Over all 50 seeds the gain is $+0.2270$ (interval $[0.1672, 0.2908]$). A matched classical-random dictionary scores only about $0.22$ (Supplementary Section S14).

\subsection{Search is ahead at the matched budget}\label{sec:n4search}
\begin{figure}[t]
\centering
\includegraphics[width=\linewidth]{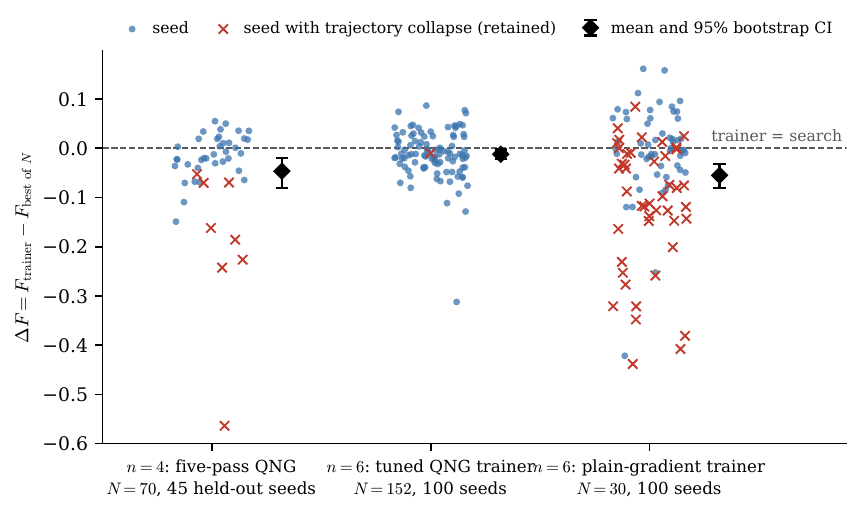}
\Description{Strip plot of per-seed fidelity differences, trainer minus matched-budget exact best-of-N search over untrained circuits (quantum-random draws, not classical-random dictionaries), for three comparisons: the five-pass QNG trainer at n=4 (45 held-out seeds), and the QNG and plain-gradient trainers at n=6 (100 seeds each). Most points lie below zero, seeds with trajectory collapses are marked with crosses, and each group's mean with its 95 percent confidence interval lies below zero.}
\caption{Trained dictionaries versus matched-budget exact best-of-$N$ search over untrained circuits. Each point is one seed's paired difference $\Delta F=F_{\mathrm{trainer}}-F_{\text{best of }N}$ in reconstruction fidelity; search draws $N$ untrained dictionaries of the same ansatz and keeps the one with the lowest local cost (never selected by $F$), with $N$ set by the trainer's circuit budget under the primary accounting. Negative values mean search is ahead. Left: the pre-specified five-pass trainer at $n=4$ ($N=70$; held-out seeds 6--50). Middle and right: the tuned QNG trainer ($N=152$) and the plain-gradient trainer ($N=30$) at $n=6$, with settings fixed at $n=4$ (seeds 1--100). Crosses mark seeds with a trajectory collapse; they are kept in all statistics. Diamonds and bars give the mean and 95\% percentile bootstrap interval. Horizontal jitter is for visibility only. In all three, the interval lies entirely below zero. These are exact-selection comparisons; no shot-matched comparison is claimed.}
\label{fig:search-dF}
\end{figure}

With $N=70$ untrained draws (accounting A), exact best-of-$N$ search reaches $F=0.9443\pm0.0220$ against $0.8977$ for the trainer on the held-out seeds, so $\Delta F=-0.0465\pm0.1044$ (interval $[-0.0800,-0.0202]$; $p=4.9\times10^{-4}$); the trainer wins on 16 of 45 seeds, collapses retained (Figure~\ref{fig:search-dF}, left). Over all 50 seeds the difference is $-0.0425$ (interval $[-0.0723,-0.0183]$). The conclusion depends on how the budget is counted. It also holds for the accountings that give $N=55$, $67$ and $150$, but if the 88 metric-tensor circuits per pass are not charged ($N=22$) search and training are statistically indistinguishable ($\Delta F=-0.0149$, interval $[-0.0505, 0.0150]$), and at $N\le 4$ the trainer beats search.

\textbf{Robustness.} On an independent family of random draws, search remains ahead ($\Delta F=-0.0489$, interval $[-0.0817,-0.0223]$, $p=1.9\times10^{-4}$); the exact expected best-of-70 fidelity computed from a pool of 512 draws per seed is $0.9468\pm0.0052$, consistent with reporting an expected maximum rather than one lucky draw set~\cite{dodge_show_2019}. Viewed at a fixed target instead of a fixed budget~\cite{hansen_anytime_2022}, the mean best-of-$N$ fidelity first reaches the trainer's mean fidelity of $0.8977$ at $N^\ast=10$ draws (interval $[6,20]$), about $0.143$ of the trainer's budget under accounting A and $0.455$ under accounting E; 7 of 45 seeds do not reach the trainer's fidelity within 256 draws and are not imputed. Classical-random dictionaries are far below the trainer even at 256 draws (expected best-of-256 fidelity $0.5258$ against $0.8977$). Full results are in Supplementary Sections S18, S22 and S24.

\subsection{Search with noisy selection}\label{sec:noisy}
Exact selection is optimistic for search: on hardware the local cost is estimated from finite shots, and picking the best of many noisy estimates inflates the selected candidate's apparent score~\cite{smith_optimizers_2006}. We therefore re-selected the same 70 draws per seed by a shot-noisy estimate of the local cost (32 swap-test overlaps, $S$ shots each, 200 noise realisations per seed) and scored the selected draw by its exact fidelity; the trainer receives no shot noise, so the comparison is one-sided. At $S=1024$ shots per overlap, noisy search reaches $0.9176\pm0.0154$ against $0.8977$ for the trainer, and the gap is no longer resolved ($\Delta F=-0.0198$, interval $[-0.0512, 0.0061]$, $p=0.210$; the noisy pick coincides with the exact-best draw in 25.2\% of realisations, with mean selection regret $0.0267$). The exact-selection gap persists at $S=4096$ ($-0.0390$, interval $[-0.0706,-0.0123]$) and reverses at $S=64$ in favour of the trainer ($+0.0871$, interval $[0.0559, 0.1124]$). The smallest tested budget at which search regains a resolved lead is $S=1536$ shots per overlap ($-0.0279$, interval $[-0.0605,-0.0021]$, $p=0.057$); that recovery is borderline and leans on trajectory-collapse seeds. Matched-budget search therefore has an edge over training only when its cost can be evaluated accurately; Supplementary Sections S26--S32 give the shot-budget, draw-budget and joint trade-offs.

\subsection{Why the gap does not simply close}\label{sec:n4tune}
Two mechanism tests on the same cell did not close the gap with the pre-specified trainer. Keeping the pass with the lowest local cost (the rule used by the tuned trainers) leaves search ahead by $0.0198$ (interval $[-0.0369,-0.0056]$, $p=0.010$), and an objective that is equivalent to the fidelity itself on this one-atom cell is worse still ($-0.1024$, interval $[-0.1457,-0.0613]$). Tuning the optimizer does close it. On a pre-specified 16-configuration grid (quantum natural gradient with learning rate $\in\{0.01,0.03,0.1,0.3\}$ and damping $\in\{10^{-6},10^{-3},10^{-1}\}$, and plain gradient with the same four learning rates), configurations were chosen on tuning seeds 1--5 by the local cost alone and evaluated on the 45 held-out seeds. The selected natural-gradient trainer (learning rate $0.1$, damping $0.1$, which lies on the edge of the grid) is statistically indistinguishable from search at $N=70$ ($\Delta F=-0.0015$, interval $[-0.0090, 0.0059]$, Holm $p=0.69$), as is the selected plain-gradient trainer (learning rate $0.03$; $\Delta F=-0.0058$, interval $[-0.0132, 0.0015]$, Holm $p=0.26$; the interval only just includes zero). These two settings are then frozen for all larger instances.

Full protocols and recomputations for these tests are in Supplementary Sections S34 and S36.

\section{Search versus training at six qubits}\label{sec:n6}
We ran the two tuned trainers of Section~\ref{sec:n4tune} at six qubits on seeds 1--100, with settings frozen from four qubits and no retuning (the six-qubit target, atoms and protocol are those of Section~\ref{sec:n4}; $d=64$). The tuned QNG trainer is matched with $N=152$ search draws and the plain-gradient trainer with $N=30$ (Section~\ref{sec:search}). The plain-gradient run was decided after the QNG result was known and is reported beside it; Holm adjustment is applied within each trainer over three comparisons (adjusting over all six comparisons gives the same conclusions). Table~\ref{tab:n6} gives the results, and Figure~\ref{fig:search-dF} (middle and right) the per-seed differences.

\begin{table}[t]
\caption{Six-qubit results, seeds 1--100. $\Delta F$ is the trainer's fidelity minus the comparator's, per seed, averaged; negative values mean the comparator is ahead. Intervals are 95\% percentile bootstrap intervals; $p$ is Holm-adjusted over three comparisons per trainer. Noisy search selects with 1,024 shots per overlap term and 200 noise realisations; the trainer receives no shot noise.}\label{tab:n6}
\scriptsize\setlength{\tabcolsep}{1.5pt}
\begin{tabular}{@{}llllll@{}}
\toprule
Trainer & Comparison & $\Delta F$ & 95\% interval & Holm $p$ & Outcome \\
\midrule
QNG & vs. untrained start & +0.3323 & [+0.2896, +0.3750] & 3.0$\times10^{-5}$ & training better \\
QNG & vs. exact search ($N=152$) & $-$0.0121 & [$-$0.0225, $-$0.0025] & 0.0135 & search better \\
QNG & vs. noisy search ($N=152$) & +0.0737 & [+0.0646, +0.0818] & 3.0$\times10^{-5}$ & training better \\
Plain-grad. & vs. untrained start & +0.2617 & [+0.2133, +0.3112] & 3.0$\times10^{-5}$ & training better \\
Plain-grad. & vs. exact search ($N=30$) & $-$0.0548 & [$-$0.0802, $-$0.0314] & 6.0$\times10^{-5}$ & search better \\
Plain-grad. & vs. noisy search ($N=30$) & +0.0190 & [$-$0.0044, +0.0408] & 0.103 & no difference detected \\
\bottomrule
\end{tabular}
\end{table}

Gain over the trainer's own start survives at six qubits for both trainers. The four-qubit tie with search does not extend: matched-budget search is ahead of both trainers. The gap for the QNG trainer is small (0.012), that for the plain-gradient trainer larger (0.055), and for the plain-gradient trainer 45 of 100 trajectories show a collapse, all retained. Against search with noisy selection the QNG trainer is ahead; the plain-gradient trainer shows no detectable difference. As the trainers receive no shot noise, these noisy-search comparisons favour the trainer and are not shot-matched. The tuned trainers were not retuned at six qubits, which is a limitation of this cell. Full protocols, per-seed figures and independent recomputations are in Supplementary Sections S38--S41.

\section{Results at eight qubits (post-hoc extension)}\label{sec:n8}
\textbf{Why this experiment, and how it is disclosed.} After the four- and six-qubit results were known, and after a journal desk rejection that cited small instance sizes, we added an eight-qubit instance (256-dimensional state space). It is a \emph{post-hoc, data-informed} extension. Its design copies the six-qubit protocol exactly and its decision rules were fixed in a time-stamped pre-registration (\texttt{PREREG-LOCK-n8.md}, SHA-256 \texttt{\seqsplit{8c35343d399951081cd52cf304c3e5004f242fdf97ba26f39c543b33d48efae6}}, locked 3 December 2026 at 08:33 US Eastern time) before any registered seed was run, so it is pre-registered relative to its own run but not relative to the original study. Both optimizers keep the settings fixed at four qubits and are \emph{not} retuned. The experiment uses seeds 1--100, an exact statevector simulation (no hardware), fresh random-draw streams, and the same circuit-execution accounting as before. The accounting, locked before the run and described in Section~\ref{sec:search}, gives the trainer 2,378 circuit executions per seed (a tape-level count of 30 gate applications and 404 metric-tensor circuits; the atom itself has four independent parameters), and each random draw costs 9, so the matched exact search uses \(N=264\) draws; a cheaper accounting without the metric tensor (used for the plain-gradient trainer) gives \(N=39\). Hyperparameters were not changed after seeing data, and no seed was dropped; trajectory collapses are kept in all statistics. A timing pilot on two unregistered seeds preceded the lock. The full run took about 18 minutes (QNG trainer) and 5 minutes (plain-gradient trainer) on four workers.

\textbf{Results.} Table~\ref{tab:n8} reports the paired fidelity difference \(\Delta F\) (trainer minus comparator) with 95\% bootstrap intervals, Holm-adjusted \(p\)-values over the three comparisons of each trainer, and the outcome. Training improves substantially on its own untrained start for both trainers. Against exact best-of-\(N\) search at the matched budget, search is ahead for both: by 0.0191 for the QNG trainer (the trainer is better on 35 of 100 seeds) and by 0.1556 for the plain-gradient trainer (better on 21 of 100 seeds). When the search arm must select using shot-noisy cost estimates (1,024 shots per overlap term, 200 noise replicates) the QNG trainer, which receives no shot noise, is ahead; this comparison favours the trainer by construction and is not shot-matched. The plain-gradient trainer shows no detectable difference from noisy search. Mean fidelities are 0.8258 (QNG trainer), 0.6465 (plain-gradient trainer), 0.8449 (exact search, \(N=264\)), 0.8021 (exact search, \(N=39\)) and 0.4520 (untrained start). The QNG trainer has 2 trajectory collapses in 100 seeds and the plain-gradient trainer has 70. Excluding collapsed seeds, search stays ahead of the QNG trainer by 0.0197 (interval $-$0.0324, $-$0.0083, descriptive only) and ahead of the plain-gradient trainer by 0.1022 (30 non-collapsed seeds, descriptive only). A descriptive comparison with the pre-specified five-pass trainer gives mean fidelity 0.7197.

\begin{table}[t]
\caption{Eight-qubit results, seeds 1--100. \(\Delta F\) is the trainer's fidelity minus the comparator's, per seed, averaged; negative values mean the comparator is ahead. Intervals are 95\% percentile bootstrap intervals; \(p\) is a Holm-adjusted two-sided paired sign-flip test over three comparisons per trainer. Source: \texttt{n8\_Qstar.json}, \texttt{n8\_Pstar.json}.}\label{tab:n8}
\scriptsize\setlength{\tabcolsep}{1.5pt}
\begin{tabular}{@{}llllll@{}}
\toprule
Trainer & Comparison & \(\Delta F\) & 95\% interval & Holm \(p\) & Outcome \\
\midrule
QNG & vs. untrained start & +0.3738 & [+0.3309, +0.4170] & 3.0$\times10^{-5}$ & training better \\
QNG & vs. exact search & $-$0.0191 & [$-$0.0311, $-$0.0075] & 1.5$\times10^{-3}$ & search better \\
QNG & vs. noisy search & +0.1708 & [+0.1592, +0.1812] & 3.0$\times10^{-5}$ & training better \\
Plain-grad. & vs. untrained start & +0.1945 & [+0.1425, +0.2477] & 3.0$\times10^{-5}$ & training better \\
Plain-grad. & vs. exact search & $-$0.1556 & [$-$0.1947, $-$0.1190] & 3.0$\times10^{-5}$ & search better \\
Plain-grad. & vs. noisy search & +0.0117 & [$-$0.0260, +0.0467] & 0.534 & no difference detected \\
\bottomrule
\end{tabular}
\end{table}

\textbf{Analytic Haar reference (post-lock, not a prediction).} For a Haar-random state and a fixed target in dimension \(d=2^n\), the fidelity follows a Beta\((1,d-1)\) distribution, so the best of \(N\) independent draws \emph{selected by the fidelity itself} has distribution function \((1-(1-x)^{d-1})^N\). Its mean is \(1-\tfrac{1}{d-1}B\bigl(\tfrac{1}{d-1},N+1\bigr)\) and its median is \(1-(1-2^{-1/N})^{1/(d-1)}\). Table~\ref{tab:haar} lists these values at the matched budgets for four, six and eight qubits. They were computed analytically, with no simulation, and recorded in a separate addendum (\texttt{PREREG-ADDENDUM-haar-reference.md}, SHA-256 \texttt{\seqsplit{aa9722767cce75b984141ebc1bd77e17b689603ff29c4afcebd0b0b11ff2c25b}}) \emph{after} the eight-qubit pre-registration was locked and after the QNG-trainer result had been seen. They are therefore a post-lock analytic reference and not a pre-registered prediction. Two caveats apply. First, untrained shallow circuits are not Haar-random, and the observed best-of-\(N\) fidelities (for example 0.845 at eight qubits with \(N=264\)) are far above the Haar values, so the ansatz concentrates fidelity much more than Haar states do. Second, the reference selects by fidelity, an oracle that is unavailable in practice, whereas our search selects by a locally measurable cost; the two are different selection rules. The reference does show the expected qualitative trend that a random draw's fidelity shrinks as \(1/d\), which is why an untrained-circuit baseline is informative only because the ansatz is structured.

\begin{table}[t]
\caption{Analytic Haar reference: expected fidelity of one random draw (\(1/d\)), expected maximum and median maximum over \(N\) draws selected by fidelity. Accounting A includes the metric-tensor circuits; accounting E excludes them.}\label{tab:haar}
\small
\begin{tabular}{@{}lllllll@{}}
\toprule
\(n\) & \(d\) & Accounting & \(N\) & \(1/d\) & Mean max & Median max \\
\midrule
4 & 16 & A & 70 & 0.062500 & 0.272891 & 0.265082 \\
4 & 16 & E & 22 & 0.062500 & 0.215423 & 0.206698 \\
6 & 64 & A & 152 & 0.015625 & 0.084929 & 0.082037 \\
6 & 64 & E & 30 & 0.015625 & 0.061255 & 0.058224 \\
8 & 256 & A & 264 & 0.003906 & 0.023836 & 0.023039 \\
8 & 256 & E & 39 & 0.003906 & 0.016530 & 0.015714 \\
\bottomrule
\end{tabular}
\end{table}

\textbf{What the eight-qubit result adds and does not add.} It extends the pattern seen at six qubits to a third size under frozen settings: training helps relative to its own start, and matched-budget search is nonetheless ahead. It does not show that a retuned trainer would fail, that the pattern holds beyond eight qubits, or anything about shot-limited hardware. The effect size for the QNG trainer is small (about two percentage points of fidelity) and the trainer wins on 35 of 100 seeds, so the result is a modest, consistent edge for search and not a large gap.

\section{A single hardware check at four qubits}\label{sec:hw}
All search-versus-training results in this paper are exact statevector simulations. We also ran one pre-registered hardware check of the four-qubit cell on the IBM Quantum device \texttt{ibm\_\allowbreak{}fez}; full details, including the disclosure of one invalid first job, are in Supplementary Section~S42. The check does \emph{not} test the search-versus-training question. It compares, on hardware, the trained dictionary atom with the untrained atom from the same seed, for the held-out seeds 6--50 ($n=45$), using compute--uncompute fidelity estimation with 4,000 shots per circuit, dynamical decoupling only, and no readout mitigation. The mean fidelity gain of training over the untrained atom on hardware is $\Delta F_{\mathrm{hw}}=+0.1310$ (95\% bootstrap interval $[0.0844,\,0.1785]$); the trained atom is better on 36 seeds, the untrained atom on 8, with one tie. The same circuits simulated without noise give $+0.2348$ (interval $[0.1679,\,0.3046]$), so the hardware retains about 0.558 of the noiseless gain. This shows that the ordering of trained over untrained atoms survives on one device for one cell. It makes no claim about search versus training on hardware, and no advantage or scaling claim. An earlier job was invalid because of a circuit-construction defect; its data are not used, and the order of events is disclosed in the Supplementary Information.

\section{Discussion and limitations}\label{sec:disc}
\textbf{What the evidence supports.} Across three problem sizes, training reliably improves on a trainer's own untrained start, yet exact best-of-$N$ search over untrained circuits at a matched circuit-execution budget is ahead of the trainer (four qubits: $-0.0465$; six: $-0.0121$ for the tuned QNG trainer and $-0.0548$ for the plain-gradient trainer; eight: $-0.0191$ and $-0.1556$). For the tuned QNG trainer the gap is small and stable (about one to two percentage points of fidelity), and with optimizer settings tuned at four qubits the four-qubit gap closes. A fair summary is that matched-budget search is a strong baseline that a trained quantum dictionary must beat before it is claimed to learn something that search cannot.

\textbf{Why search is strong at small $n$.} For a Haar-random state the fidelity with a fixed target in dimension $d=2^n$ is Beta$(1,d-1)$ distributed, so a random draw scores $1/d$ on average and the best of $N$ draws \emph{selected by the fidelity itself} has expected value of only $0.27$, $0.085$ and $0.024$ at the matched budgets for $n=4,6,8$ (Table~\ref{tab:haar}). The structured ansatz is far from Haar: the observed best-of-$N$ fidelities are above $0.84$. Untrained draws are informative here because the ansatz concentrates its fidelity, not because random search is generically strong, and we make no claim that the pattern extends to larger $n$.

\textbf{Limitations.}
\begin{itemize}
\item \emph{Seed counts.} The seed count differs by result and the abstract states each one. The seven rows of Table~\ref{tab:table1} are \emph{pilot} cells with five seeds each (seeds 1--5) and support no search-versus-training conclusion. The conclusions rest on 45 held-out seeds (seeds 6--50) at four qubits and on 100 seeds (seeds 1--100) at each of six and eight qubits. Only the production TFIM row of Table~\ref{tab:table1} has a powered 50-seed rerun; the other six pilot rows have not been rerun at larger seed counts.
\item \emph{Instance size and frozen settings.} All instances are small (four, six and eight qubits) and simulated exactly. Optimizer settings were fixed at four qubits and not retuned at six or eight qubits; a tuned trainer at larger sizes might narrow or reverse the gap, and we cannot rule that out. The eight-qubit experiment was designed after the four- and six-qubit results and after a journal rejection that cited small instance sizes, so it is a post-hoc, data-informed extension, pre-registered relative to its own run (Section~\ref{sec:n8}). The Haar reference (Section~\ref{sec:n8}) was computed after that registration, after the first eight-qubit result had been seen.
\item \emph{Exact selection and budget accounting.} Search selects by an exactly simulated local cost, and the trainer is exact. The noisy-selection arm shows that the comparison changes when selection is noisy, but no shot-matched comparison of trainer and search, in which both receive shot noise, is claimed. The matched budgets depend on the circuit accounting: the locked formula counts tape-level gate applications, which outnumber the atom's four independent parameters, and at four qubits the conclusion changes if metric-tensor circuits are not charged. We do not reopen the locked values of $N$.
\item \emph{Trajectory collapses.} The plain-gradient trainer collapses on many seeds (70 of 100 at eight qubits), and its gap to search is carried largely by these seeds; the gap to search is smaller, but still present, among non-collapsed seeds. All collapses are retained in the reported statistics.
\item \emph{Hardware.} The hardware result is one four-qubit check of trained against untrained atoms; there is no hardware comparison with search.
\item \emph{Theory.} The paper establishes no generalization or recovery guarantee and no quantum advantage; the ansatz families used here are classically simulable. The monotone-descent proposition of Section~\ref{sec:trainability} does not cover the production training arm as run (local moment cost, keep-best-pass, step-size bound not verified).
\item \emph{Pilot table baselines.} The mutual coherence of the classical K-SVD dictionary is not reported, and the K-SVD and PCA baselines use tomographed states, a different measurement model from overlap-only Q-SDL.
\end{itemize}

\section{Open questions}\label{sec:open}
We leave two questions open. Neither is used in any empirical result, and nothing in the paper depends on their answers.

\textbf{Sharper generalization.} Lemma~\ref{lem:cover} bounds a uniform deviation with the parameter count $p$ in the exponent. Conjecture~\ref{conj:dla} asks whether $p$ can be replaced by a quantity that depends on the dynamical Lie algebra.

\begin{conjecture}[Lie-algebra covering exponent]\label{conj:dla}
Under the assumptions of Lemma~\ref{lem:cover} (i.i.d. samples, Lipschitz circuits, exact overlaps), the parameter count $p$ in Lemma~\ref{lem:cover} can be replaced by $\min(p,\dim\mathfrak{g})$, where $\mathfrak{g}$ is the dynamical Lie algebra of the ansatz.
\end{conjecture}
We could not prove this and no published theorem does. Related results point in different directions: uniform covering and Rademacher bounds of the type in Lemma~\ref{lem:cover} do not by themselves explain why quantum models work~\cite{gil-fuster_understanding_2024}; Larocca et al.\ bound the rank of the quantum Fisher information matrix by $\dim\mathfrak{g}$~\cite{larocca_theory_2023}, which is a statement about capacity and not about the sample complexity of $\mathcal{H}_{K,s,U}$; and a generalization bound of Ohno~\cite{ohno_generalization_2025} is weaker than $\min(p,\dim\mathfrak{g})$ and does not treat $K$-atom dictionaries. The conjecture is a target, not a result. Neither the pilot table nor the search comparisons bear on it, and it does not discharge the recovery-guarantee gap.

\textbf{Recovery after atoms move.} We do not know whether OMP recovers the planted support on a dictionary whose atoms have been moved by per-atom natural-gradient updates (the recovery-guarantee gap of Section~\ref{sec:related}); no value of the mutual coherence of the learned dictionary is reported.

\subsection{Trainability propositions}\label{sec:trainability}
\providecommand{\qsnorm}[1]{\lVert #1\rVert}

This subsection collects statements about the trainability of the atoms and of the alternating scheme.
Propositions~\ref{prop:haar}--\ref{prop:descent} are proved here; Propositions~\ref{prop:mcclean}--\ref{prop:qng}
are citations of published results, and for each we say which hypotheses our setting meets and which it does not;
Proposition~\ref{prop:dla} reports a computed algebraic fact. None of them is used in the empirical results, and none of
them is a guarantee that training succeeds. Everything we cannot prove is collected at the end of the subsection.

\paragraph{Setting and notation.}
An atom is a pure state $|d(\theta)\rangle=U(\theta)|\psi_0\rangle$ on $n$ qubits, $d=2^n$, with
$U(\theta)=W_P\,e^{-i\theta_P H_P}\cdots W_1\,e^{-i\theta_1 H_1}\,W_0$, where the $W_k$ are fixed unitaries and each $H_k$ is
Hermitian with $h_k:=\qsnorm{H_k}$ (operator norm). For the production atom (open-chain transverse-field Ising Hamiltonian
variational ansatz, depth $L$, reference state $|+\rangle^{\otimes n}$) each layer applies
$e^{-i\gamma_\ell\sum_{j=1}^{n-1}Z_jZ_{j+1}}$ and then $e^{-i\beta_\ell\sum_{j=1}^{n}X_j}$, with one angle shared by all gates of the
same type in a layer. Thus $P=2L$ parameters per atom, $h_{\gamma}=n-1$, $h_{\beta}=n$, and
\begin{equation}\label{eq:Hdef}
  \mathsf H^2:=\sum_{k=1}^{P}h_k^2 = L\,\bigl((n-1)^2+n^2\bigr)=L\,(2n^2-2n+1).
\end{equation}
(If every gate carries its own angle and each $e^{-i\theta H_k}$ is a Pauli rotation $e^{-i\theta G/2}$ with $G$ a Pauli string,
then $h_k=1/2$ and $\mathsf H^2=P/4$.) The fidelity of an atom with a unit target $|x\rangle$ is
$F(\theta)=|\langle x|d(\theta)\rangle|^2$ and the infidelity cost is $C=1-F$. Fidelity is a global cost: it is the expectation of
the rank-one projector $|x\rangle\langle x|$, which acts on all $n$ qubits. The overlap Gram matrix of a dictionary is
$G_{jk}=\langle d_j|d_k\rangle$ and $b_j=\langle d_j|x\rangle$ as in the Methods.

\subsubsection*{A reference curve for best-of-$N$ search: Haar-random atoms}

\begin{proposition}[Haar oracle best-of-$N$ reference]\label{prop:haar}
Let $|x\rangle$ be a fixed unit vector in $\mathbb C^d$, $d=2^n\ge 2$, put $m=d-1$, and let $|\phi_1\rangle,\dots,|\phi_N\rangle$ be
independent Haar-random pure states. Write $F_i=|\langle x|\phi_i\rangle|^2$ and $F_{\max}=\max_i F_i$. Then:
\begin{enumerate}
\item[(a)] $F_i\sim\mathrm{Beta}(1,m)$, with density $m(1-f)^{m-1}$ on $[0,1]$, mean $1/d$ and variance $(d-1)/\bigl(d^{2}(d+1)\bigr)$.
\item[(b)] $\Pr[F_{\max}\le t]=\bigl(1-(1-t)^{m}\bigr)^{N}$ for $t\in[0,1]$.
\item[(c)] $\displaystyle \mathbb E[F_{\max}]=1-\frac{\Gamma(1+1/m)\,\Gamma(N+1)}{\Gamma(N+1+1/m)}$.
\item[(d)] The median of $F_{\max}$ is $\;1-\bigl(1-2^{-1/N}\bigr)^{1/m}$.
\item[(e)] For fixed $N$, $\;m\,\mathbb E[F_{\max}]\to H_N:=\sum_{k=1}^{N}1/k$ as $m\to\infty$, and in fact $\mathbb E[F_{\max}]=H_N/m+O(m^{-2})$.
Since $H_N=\ln N+\gamma_{\mathrm E}+O(1/N)$, with $\gamma_{\mathrm E}$ Euler's constant, this is the $(\ln N+\gamma_{\mathrm E})/d$ scaling.
\end{enumerate}
\end{proposition}

\begin{proof}
(a) By unitary invariance of the Haar measure we may take $|x\rangle=e_1$. A Haar-random state has the law of $g/\qsnorm{g}$ with
$g\in\mathbb C^d$ a vector of independent standard complex Gaussians (the normalised Gaussian is uniform on the unit sphere of
$\mathbb C^d$, which is the Haar measure on pure states). Hence $F=|g_1|^2/\sum_{k}|g_k|^2$. The variables $|g_k|^2$ are independent
$\mathrm{Exp}(1)=\mathrm{Gamma}(1,1)$, so $|g_1|^2\sim\mathrm{Gamma}(1)$ and $\sum_{k\ge2}|g_k|^2\sim\mathrm{Gamma}(m)$ are independent, and
the ratio $A/(A+B)$ of independent $A\sim\mathrm{Gamma}(a)$, $B\sim\mathrm{Gamma}(b)$ is $\mathrm{Beta}(a,b)$. With $(a,b)=(1,m)$ the
density is $m(1-f)^{m-1}$. The mean of $\mathrm{Beta}(1,m)$ is $1/(m+1)=1/d$ and its variance is $m/((m+1)^2(m+2))=(d-1)/(d^2(d+1))$.

(b) By (a), $\Pr[F_i>t]=\int_t^1 m(1-f)^{m-1}df=(1-t)^m$, so $\Pr[F_i\le t]=1-(1-t)^m$. Independence gives
$\Pr[F_{\max}\le t]=(1-(1-t)^m)^N$.

(c) Put $Y=1-F_{\max}\in[0,1]$. By (b), $\Pr[Y>y]=\Pr[F_{\max}<1-y]=(1-y^{m})^{N}$, so
$\mathbb E[Y]=\int_0^1(1-y^m)^N\,dy$. Substituting $u=y^m$, $dy=\tfrac1m u^{1/m-1}du$, gives
$\mathbb E[Y]=\tfrac1m\int_0^1u^{1/m-1}(1-u)^Ndu=\tfrac1m B(1/m,N+1)=\tfrac1m\,\Gamma(1/m)\Gamma(N+1)/\Gamma(N+1+1/m)$.
Since $\tfrac1m\Gamma(1/m)=\Gamma(1+1/m)$, $\mathbb E[F_{\max}]=1-\mathbb E[Y]$ is the stated expression.

(d) Setting $(1-(1-t)^m)^N=\tfrac12$ gives $(1-t)^m=1-2^{-1/N}$, hence the stated $t$; the cdf is continuous and strictly increasing on $[0,1]$.

(e) Write $\varepsilon=1/m$. From (c), $1-\mathbb E[F_{\max}]=\exp\bigl(\ln\Gamma(1+\varepsilon)-\ln\Gamma(N+1+\varepsilon)+\ln\Gamma(N+1)\bigr)$.
The function $\ln\Gamma$ is smooth near $1$ and near $N+1$, and its derivative is the digamma function $\psi$, so the exponent equals
$\varepsilon\bigl(\psi(1)-\psi(N+1)\bigr)+O(\varepsilon^2)=-\varepsilon H_N+O(\varepsilon^2)$, using $\psi(N+1)-\psi(1)=H_N$. Therefore
$\mathbb E[F_{\max}]=1-e^{-\varepsilon H_N+O(\varepsilon^2)}=\varepsilon H_N+O(\varepsilon^2)$.
\end{proof}

\begin{remark}[Status of this reference]\label{rem:haar-status}
Proposition~\ref{prop:haar} is an \emph{oracle} reference: the best draw is selected by the fidelity $F$ itself, which requires knowing the
target. The best-of-$N$ search arm in our experiments selects by a locally measurable cost and never by $F$, so it follows a different
selection rule. The reference was computed and recorded \emph{after} the eight-qubit pre-registration had been locked and after the
eight-qubit trained arm had been run and seen; it is therefore \emph{not} a pre-registered prediction and must not be read as one. It also
does not describe our atoms: untrained shallow circuits of the production family are far from Haar-distributed, and the search arm reaches
much higher fidelities than the values below. The only role of the reference is to show what selection among $N$ Haar-random states would
achieve, as a floor against which the shallow family's structure can be judged.
The mean and variance in part~(a) depend only on the first two moments of $F$, which are polynomials of degree $(2,2)$ in the state, so they also hold for any ensemble of states that forms a 2-design; the Beta law in (a) and everything after it uses the full Haar measure.
\end{remark}

Table~\ref{tab:haar} lists $\mathbb E[F_{\max}]$ and the median from Proposition~\ref{prop:haar}(c),(d) at the values of $N$ used in the matched-budget
comparisons. In that table, accounting A (all circuit executions, including the metric-tensor tape list) is the full count and accounting E (metric-tensor circuits not charged) is the first-order count; the values of $N$ are those of the locked result files. The tabulated expectations and medians are taken from the machine-readable file of the reference computation, not retyped.

\begin{remark}[Global fidelity cost and 2-designs]\label{rem:haarglobal}
Proposition~\ref{prop:haar}(a) and (b) give an elementary, fully proved instance of cost concentration for a global cost: for a Haar-random
atom, $\Pr[F\ge t]=(1-t)^{d-1}\le e^{-(d-1)t}$, so the fidelity with a fixed target is of order $1/d$ with fluctuations of the same order. This
concerns the value of the cost, not its gradient, and it concerns Haar-random atoms, not our shallow family.
\end{remark}

\subsubsection*{Smoothness of the atom cost}

\begin{proposition}[Lipschitz bounds for the atom cost]\label{prop:smooth}
Let $|d(\theta)\rangle$ be as in the setting above, with $\mathsf H^2=\sum_kh_k^2$. For a Hermitian observable $O$ put $C_O(\theta)=\langle d(\theta)|O|d(\theta)\rangle$.
Then for all $\theta\in\mathbb R^P$:
\begin{enumerate}
\item[(a)] $|\partial_kC_O|\le 2h_k\qsnorm O$ and $|\partial_j\partial_kC_O|\le 4h_jh_k\qsnorm O$. Consequently
$\qsnorm{\nabla C_O}_2\le 2\mathsf H\qsnorm O$ and the Hessian satisfies $\qsnorm{\nabla^2C_O}_{\mathrm{op}}\le\qsnorm{\nabla^2C_O}_F\le 4\mathsf H^2\qsnorm O$.
\item[(b)] For Pauli-rotation gates $e^{-i\theta_kG_k/2}$ (so $h_k=1/2$, $\mathsf H^2=P/4$): $|\partial_kC_O|\le\qsnorm O$, $|\partial_j\partial_kC_O|\le\qsnorm O$,
$\qsnorm{\nabla C_O}_2\le\sqrt P\,\qsnorm O$ and $\qsnorm{\nabla^2C_O}_{\mathrm{op}}\le P\,\qsnorm O$.
\item[(c)] For the infidelity cost $C=1-F$ (so $O=|x\rangle\langle x|$, $\qsnorm O=1$), the bounds in (a) hold, and in addition
$|\partial_kC|\le 2h_k\sqrt{F(\theta)}$, hence $\qsnorm{\nabla C}_2\le 2\mathsf H\sqrt{F(\theta)}$.
\item[(d)] For a local moment-matching cost $C_{\mathrm{loc}}(\theta)=\sum_{m=1}^{M}\bigl(\langle d(\theta)|O_m|d(\theta)\rangle-t_m\bigr)^2$ with
$\qsnorm{O_m}\le1$ and $|t_m|\le 1$ (for the nearest-neighbour $ZZ$ and $X$ moments on an open chain, $M=2n-1$):
$\qsnorm{\nabla C_{\mathrm{loc}}}_2\le 8M\mathsf H$ and $\qsnorm{\nabla^2C_{\mathrm{loc}}}_{\mathrm{op}}\le 24M\mathsf H^2$.
\item[(e)] For fixed $r\in\mathbb C^d$ and $\alpha\in\mathbb C$, the residual $f(\theta)=\qsnorm{r-\alpha|d(\theta)\rangle}^2$ has
$\qsnorm{\nabla^2f}_{\mathrm{op}}\le 2|\alpha|\,\qsnorm r\,\mathsf H^2$.
\end{enumerate}
In each case the cost is, as a function of any single parameter $\theta_k$ with the others fixed, a finite trigonometric sum; in particular it is real-analytic, and the stated bounds hold for all $\theta\in\mathbb R^P$.
\end{proposition}

\begin{proof}
Write $|d_k\rangle$ for the state obtained by stopping the circuit just before gate $e^{-i\theta_kH_k}$ is applied, so that
$\partial_k|d\rangle=-i\,U_{>k}H_k|d_k\rangle$ with $U_{>k}$ unitary, and $\qsnorm{\partial_k|d\rangle}=\qsnorm{H_k|d_k\rangle}\le h_k$. For $j<k$ (the case $j>k$ is symmetric),
$\partial_j\partial_k|d\rangle=-U_{>k}H_kU_{(j,k]}H_j|d_j\rangle$ up to a phase and a unitary, with norm at most $h_jh_k$; for $j=k$, $\partial_k^2|d\rangle=-U_{>k}H_k^2|d_k\rangle$ has norm at most $h_k^2$.

(a) $\partial_kC_O=2\,\mathrm{Re}\langle\partial_kd|O|d\rangle$, so $|\partial_kC_O|\le2h_k\qsnorm O$. Next,
$\partial_j\partial_kC_O=2\,\mathrm{Re}\bigl(\langle\partial_j\partial_kd|O|d\rangle+\langle\partial_kd|O|\partial_jd\rangle\bigr)$, so $|\partial_j\partial_kC_O|\le2(h_jh_k+h_jh_k)\qsnorm O=4h_jh_k\qsnorm O$.
Then $\qsnorm{\nabla C_O}_2^2\le4\qsnorm O^2\sum_kh_k^2$ and $\qsnorm{\nabla^2C_O}_F^2\le16\qsnorm O^2\sum_{j,k}h_j^2h_k^2=16\qsnorm O^2\mathsf H^4$; the operator norm is at most the Frobenius norm.

(b) Put $h_k=1/2$ in (a).

(c) $C=1-\langle d|x\rangle\langle x|d\rangle$, and $\partial_kC=-2\,\mathrm{Re}\bigl(\langle d|x\rangle\langle x|\partial_kd\rangle\bigr)$. Now $|\langle d|x\rangle|=\sqrt F$ and $|\langle x|\partial_kd\rangle|\le\qsnorm{\partial_kd}\le h_k$.

(d) Let $m_a(\theta)=\langle d|O_a|d\rangle$ and $\delta_a=m_a-t_a$, so $|\delta_a|\le2$. By (a), $\qsnorm{\nabla m_a}_2\le2\mathsf H$ and $\qsnorm{\nabla^2m_a}_{\mathrm{op}}\le4\mathsf H^2$. Then
$\nabla C_{\mathrm{loc}}=2\sum_a\delta_a\nabla m_a$ has norm at most $2M\cdot2\cdot2\mathsf H=8M\mathsf H$, and
$\nabla^2C_{\mathrm{loc}}=2\sum_a(\nabla m_a\nabla m_a^{\top}+\delta_a\nabla^2m_a)$ has operator norm at most $2M(4\mathsf H^2+2\cdot4\mathsf H^2)=24M\mathsf H^2$.

(e) $f=\qsnorm r^2+|\alpha|^2-2\,\mathrm{Re}\bigl(\bar\alpha\langle d|r\rangle\bigr)$ (using $\qsnorm d=1$). The second derivatives of $\mathrm{Re}(\bar\alpha\langle d|r\rangle)$ are bounded in modulus by $|\alpha|\qsnorm r\,h_jh_k$, so the Hessian entries of $f$ are at most $2|\alpha|\qsnorm r\,h_jh_k$ and the Frobenius bound gives $2|\alpha|\qsnorm r\,\mathsf H^2$.

Finally, in the single parameter $\theta_k$, the matrix entries of $e^{-i\theta_kH_k}$ are finite sums of terms $e^{-i\theta_k\lambda}$ over eigenvalues $\lambda$ of $H_k$, so each cost above, being a polynomial in these entries and their conjugates, is a finite trigonometric sum in $\theta_k$.
\end{proof}

\begin{remark}
The constants are worst-case and conservative. For the production atom, $\mathsf H^2=L(2n^2-2n+1)$ by \eqref{eq:Hdef}, which grows quadratically in $n$ even though the number of parameters is fixed at $P=2L$; the gradient bound is not a statement that gradients are large, only that they cannot be larger than this. Part (c) is the useful direction: it holds for \emph{every} ansatz of the stated form and says that wherever the fidelity to the target is small, the infidelity cost is nearly flat in every parameter, with gradient norm at most $2\mathsf H\sqrt F$. This is a deterministic upper bound, not an average-case statement.
\end{remark}

\subsubsection*{Monotone descent of the alternating scheme}

We analyse the scheme in the following abstract form. Let $x$ be a unit target and let a dictionary $\{d_k(\theta_k)\}_{k=1}^K$ of unit-norm atoms of the above form be given. The objective is the best $s$-sparse residual
\[
  J(\theta)=\min_{|S|\le s,\ \alpha\in\mathbb C^{S}}\Bigl\|x-\sum_{k\in S}\alpha_k|d_k(\theta_k)\rangle\Bigr\|^2 .
\]
One outer pass is: (i) a \emph{coding step} that, with the atoms fixed, returns a support $S$ and coefficients $\alpha$ with residual no larger than that of the previous code; (ii) a \emph{dictionary step} that moves one active atom $j\in S$ by
\begin{equation}\label{eq:step}
  \theta_j^+=\theta_j-\eta\,M\,\nabla f_j(\theta_j),\qquad M=(G^{(j)}(\theta_j)+\lambda I)^{-1},
\end{equation}
where $f_j(\theta_j)=\|r_j-\alpha_j|d_j(\theta_j)\rangle\|^2$, $r_j=x-\sum_{k\in S\setminus\{j\}}\alpha_k|d_k\rangle$, and $G^{(j)}$ is the Fubini--Study metric of the single atom (Methods; $\lambda>0$ is the damping). Taking $M=I$ gives plain gradient descent. All other atoms and the code $\alpha$ are held fixed in (ii).

\begin{proposition}[Monotone descent under a non-increasing coder and a bounded step]\label{prop:descent}
Let $R_t$ denote the residual $\|x-\sum_{k\in S}\alpha_k|d_k\rangle\|^2$ of the current dictionary and code. Assume the coding step never increases $R$ (this holds if the coder is exact over supports of size at most $s$, and otherwise can be enforced by accepting a new code only if its residual is not larger). Let $\mathsf H^2=\sum_kh_k^2$ for the atom, and let $\beta\ge 2|\alpha_j|\,\|r_j\|$ be a bound along the run. If
\[
  0<\eta\le\frac{\lambda}{\beta\,\mathsf H^2},
\]
then every dictionary step satisfies
\[
  f_j(\theta_j^+)\le f_j(\theta_j)-\frac{\eta}{2}\,\nabla f_j^{\top}M\,\nabla f_j\le f_j(\theta_j).
\]
Consequently the residual $R$ is non-increasing along the run (coding steps and dictionary steps alike) and bounded below by $0$, so it converges; when the coder is exact, the value of $J$ after each coding step is this residual. Moreover $\sum_t\|\nabla f_{j_t}(\theta_{j_t})\|^2\le 2(\mathsf H^2+\lambda)R_0/\eta<\infty$, where $j_t$ is the atom moved at pass $t$ and $R_0$ is the initial residual; in particular the gradient norms at the moved atoms tend to $0$. For plain gradient descent ($M=I$) the same holds for $0<\eta\le 1/(\beta\mathsf H^2)$, with $\sum_t\|\nabla f_{j_t}\|^2\le 2R_0/\eta$.
\end{proposition}

\begin{proof}
By Proposition~\ref{prop:smooth}(e), $\|\nabla^2f_j\|_{\mathrm{op}}\le 2|\alpha_j|\|r_j\|\mathsf H^2\le\beta\mathsf H^2=:\Lambda$ everywhere, so $\nabla f_j$ is $\Lambda$-Lipschitz and, with $g=\nabla f_j(\theta)$,
$f_j(\theta-\eta Mg)\le f_j(\theta)-\eta\,g^{\top}Mg+\tfrac{\Lambda\eta^2}{2}\|Mg\|^2$.
Since $G^{(j)}$ is positive semidefinite, $0\prec M\preceq\lambda^{-1}I$, so $\|Mg\|^2=g^{\top}M^2g\le\lambda^{-1}g^{\top}Mg$, and the bound becomes
$f_j(\theta^+)\le f_j(\theta)-\eta\bigl(1-\tfrac{\Lambda\eta}{2\lambda}\bigr)g^{\top}Mg$. For $\eta\le\lambda/\Lambda$ the bracket is at least $1/2$, which gives the displayed inequality.

With the other atoms and the code held fixed, the residual of the current pair equals $f_j(\theta_j)$ before the dictionary step and $f_j(\theta_j^+)$ after it, so a dictionary step does not increase $R$; by assumption neither does a coding step. Hence $R_t$ is non-increasing, and a non-increasing sequence bounded below by $0$ converges. If the coder is exact, $R$ after a coding step is by definition $J$.

For the summability, the metric of a single atom has diagonal entries $G^{(j)}_{kk}=\langle\partial_kd|\partial_kd\rangle-|\langle d|\partial_kd\rangle|^2\le h_k^2$, so $\|G^{(j)}\|_{\mathrm{op}}\le\mathrm{tr}\,G^{(j)}\le\mathsf H^2$ and $M\succeq(\mathsf H^2+\lambda)^{-1}I$. Thus $g^{\top}Mg\ge\|g\|^2/(\mathsf H^2+\lambda)$. Summing the first display over the dictionary steps and using that the total decrease of $R$ is at most $R_0$ gives the stated bound. For $M=I$, $\|Mg\|^2=\|g\|^2$ and the same computation with $\lambda$ replaced by $1$ applies.
\end{proof}

\begin{remark}[Which hypotheses the benchmark pipeline meets]\label{rem:descent-status}
\emph{Coding step.} With $s=1$ and unit-norm atoms, the best code is $\alpha=\langle d_k|x\rangle$ for the $k$ maximising $|\langle d_k|x\rangle|$, because $\|x-\alpha d_k\|^2=1-|\langle d_k|x\rangle|^2$ at the optimal coefficient. Greedy orthogonal matching pursuit with $s=1$ is therefore exact, and the exactness hypothesis holds for exact (statevector) overlaps. For $s\ge2$ greedy pursuit is a heuristic, and so is any variational coder (for example QAOA- or VQE-based coding); monotonicity then requires the accept-if-not-worse guard stated in the proposition. It does not hold for finite-shot overlaps, where the residual is estimated with noise.\\
\emph{Objective.} The proposition concerns the residual objective $J$. The dictionary step used for the production atom trains on a local moment-matching cost (nearest-neighbour $ZZ$ and $X$ moments), not on $J$, so the proposition does not apply to that arm as run; the arms that ascend the overlap with the target (infidelity or residual cost) are the ones to which it applies, subject to the step-size condition. We make no claim that reducing the local cost reduces $J$ or raises $F$.\\
\emph{Step size.} The condition $\eta\le\lambda/(\beta\mathsf H^2)$ is a worst-case sufficient condition built from the constants of Proposition~\ref{prop:smooth}. It is very conservative: at the fixed learning rates and damping used in the experiments it is not verified, and the experiments do not apply a per-step accept-if-better rule. The runs that keep the best pass by local cost make the \emph{recorded} local-cost sequence non-increasing by construction (it is a running minimum), which says nothing about the optimiser itself.\\
\emph{Profiled variant.} A step that instead descends the profiled cost $\Phi_j(\theta_j)=\min_\alpha f_j=\|r_j\|^2-|\langle d_j(\theta_j)|r_j\rangle|^2$, i.e.\ ascends the overlap with the residual target, as the fidelity-ascent updates do, is covered by the same argument: $\Phi_j=\|r_j\|^2(1-F)$ has Hessian bounded by $4\|r_j\|^2\mathsf H^2$ (Proposition~\ref{prop:smooth}(a)), the step lowers $\Phi_j$ under $\eta\le\lambda/(4\|r_j\|^2\mathsf H^2)$, and refitting $\alpha_j$ afterwards gives a residual equal to $\Phi_j(\theta_j^+)\le\Phi_j(\theta_j)\le R$.\\
\emph{Conclusion.} The proposition gives convergence of the \emph{values} $J_t$ only. It does not assert that the parameters converge, that a limit point is stationary for $J$ (the support of the code can switch discontinuously between passes), or that the limit is a global or even a good local minimum.
\end{remark}

\subsubsection*{Barren plateaus: what the published results say about our setting}

The following three propositions are citations. We state each result in the form in which we use it, and then say which of its hypotheses our setting meets and which it does not. Constants are not restated.

\begin{proposition}[Exponential concentration for 2-design circuits; McClean et al.~\cite{mcclean_barren_2018}]\label{prop:mcclean}
Let $U(\theta)=U_-(\theta_-)\,e^{-i\theta_kH_k}\,U_+(\theta_+)$ with $U_-$ and $U_+$ independent and each distributed as a unitary 2-design on $n$ qubits, and let $C(\theta)=\langle0|U^\dagger OU|0\rangle$ for a fixed observable $O$ (the original treatment uses Pauli-sum observables with bounded norm and Pauli generators). Then $\mathbb E[\partial_kC]=0$, and $\mathrm{Var}[\partial_kC]$ decays exponentially with $n$.
\end{proposition}
\noindent\emph{Hypotheses in our setting.} Not met. Our atoms are shallow ($L=2$, $P=2L$ parameters), structured, and not 2-designs; they use a fixed product reference state $|+\rangle^{\otimes n}$ and no random parameter blocks on both sides of a gate. The proposition is relevant for two reasons only: the fidelity with a fixed target is a global cost, and Proposition~\ref{prop:haar} shows this concentration exactly at the level of the cost value for Haar-random states. It gives no statement about our atoms.

\begin{proposition}[Cost-function dependence; Cerezo et al.~\cite{cerezo_cost_2021}]\label{prop:cerezo}
For layered alternating ans\"atze whose blocks act on $m$ qubits and are independent local 2-designs, with product input states: for a \emph{global} cost (defined through an observable acting non-trivially on all $n$ qubits), the gradient vanishes exponentially in $n$ even when the circuit is shallow; for a \emph{local} cost (a sum of terms each acting on a few qubits) and depth $L=O(\log n)$, the gradient vanishes at worst polynomially in $n$. (Statement in the form of the authors' abstract; the theorems bound the variance of the partial derivatives, with precise assumptions and constants in the paper.)
\end{proposition}
\noindent\emph{Hypotheses in our setting.} Partly relevant, mostly not met. The cost to a fixed target $|x\rangle$ is global in their sense, so the global-cost half of the dichotomy is the relevant caution; the local-cost half does not rescue it, because a local moment cost (the nearest-neighbour $ZZ$ and $X$ moments) is not the fidelity. We do not claim that local-cost trainability implies fidelity trainability. Our ans\"atze are not layered alternating ans\"atze with local 2-design blocks (the transverse-field Ising ans\"atz has two global generators per layer; the hardware-efficient ansatz uses fixed $R_Y$--$R_Z$ rotations and a CNOT chain, not independent random blocks), so neither half is a theorem for our atoms.

\begin{proposition}[Lie-algebraic variance theory; Ragone et al.~\cite{ragone_lie_2024}, Fontana et al.~\cite{fontana_characterizing_2024}, Larocca et al.~\cite{larocca_diagnosing_2022}]\label{prop:lie}
Let $\mathfrak g$ be the dynamical Lie algebra generated by the (skew-Hermitian) generators of the circuit and $G=e^{\mathfrak g}$ the associated compact connected Lie group. (i) Ragone et al.\ prove an exact expression for the variance of the loss of sufficiently deep circuits, namely circuits whose distribution forms a 2-design on $G$; in the semisimple case it is a sum over the simple factors $\mathfrak g_j$ of products of the purities of the projections of the input state and of the observable onto $\mathfrak g_j$, divided by $\dim\mathfrak g_j$. (ii) Fontana et al.\ prove, for observables in $\mathfrak g$ and a 2-design on $G$, that the variance of the gradient scales inversely with $\dim\mathfrak g$. (iii) Larocca et al.\ show that the gradient scaling of problem-inspired ans\"atze such as the Hamiltonian variational ansatz is governed by the controllability of the system, diagnosed through $\mathfrak g$, and depends on the input state; they link barren plateaus to the scaling of $\dim\mathfrak g$.
\end{proposition}
\noindent\emph{Hypotheses in our setting.} Not met for the production atom, for three separate reasons. First, all of the results require the circuit to be deep enough to approximate a 2-design on $G$; the production atom has $P=2L$ parameters (here $4$) whereas $\dim\mathfrak g$ is $n^2$ or larger (Proposition~\ref{prop:dla}), so it is far from a 2-design on $G$ at depth $L=2$. Second, the fidelity observable $|x\rangle\langle x|$ for a general target is not in $i\mathfrak g$, which is the hypothesis of (ii); and the semisimplicity assumed in (i) has not been checked for the shared-angle algebra. Third, a polynomial $\dim\mathfrak g$ does not by itself make a global cost trainable: the variance in (i) is also controlled by the purity of $|x\rangle\langle x|$ in $\mathfrak g$, which we have not computed. We therefore make no claim, in either direction, about the variance of fidelity gradients at the sizes studied; they are measured, not derived. For the hardware-efficient baselines we have not computed the algebra; see the open questions.

\begin{proposition}[Quantum natural gradient; Stokes et al.~\cite{stokes_quantum_2020}]\label{prop:qng}
For a pure parameterized state $|d(\theta)\rangle$, the Fubini--Study metric is $g_{\mu\nu}=\mathrm{Re}\bigl[\langle\partial_\mu d|\partial_\nu d\rangle-\langle\partial_\mu d|d\rangle\langle d|\partial_\nu d\rangle\bigr]$, and the quantum natural gradient update is $\theta\leftarrow\theta-\eta\,g^{+}\nabla C$ (with optional damping $\lambda I$ in place of the pseudo-inverse), the discretised steepest-descent direction with respect to this metric. Stokes et al.\ give the metric for circuits of Pauli-rotation form and a block-diagonal approximation for layered circuits.
\end{proposition}
\noindent\emph{Hypotheses in our setting.} The construction applies to a single atom: our update uses the full single-atom metric of the $P=2L$ parameters, computed exactly on a statevector simulator and damped, with all other atoms and the code held fixed (so the joint metric over all atoms is never formed and the update is not a natural gradient on the reconstructed state; see Methods). This result concerns the geometry of the step; it makes no claim that natural gradient avoids barren plateaus or converges, and we do not use it for either. Proposition~\ref{prop:descent} treats the damped step only through the bound $\lambda^{-1}I\succeq M\succeq(\mathsf H^2+\lambda)^{-1}I$.

\subsubsection*{The dynamical Lie algebra of the production atom (computed)}

\begin{proposition}[Computed dimensions]\label{prop:dla}
Let $\mathfrak g_{\mathrm{sh}}(n)$ be the Lie algebra generated by $i\sum_{j=1}^{n-1}Z_jZ_{j+1}$ and $i\sum_{j=1}^{n}X_j$ (the two generators of the production atom, one angle per type per layer), and $\mathfrak g_{\mathrm{ind}}(n)$ the Lie algebra generated by the $2n-1$ individual terms $iZ_jZ_{j+1}$ ($1\le j\le n-1$) and $iX_j$ ($1\le j\le n$). A deterministic nested-commutator closure (the real span of iterated commutators of the generators, orthonormalised in the Hilbert--Schmidt inner product, until no new element appears) gives, for $n=2,\dots,8$:
\begin{center}
\begin{tabular}{rrrrrrrr}
\hline
$n$ & 2 & 3 & 4 & 5 & 6 & 7 & 8\\
\hline
$\dim\mathfrak g_{\mathrm{sh}}(n)$ & 4 & 9 & 16 & 25 & 36 & 49 & 64\\
$\dim\mathfrak g_{\mathrm{ind}}(n)$ & 6 & 15 & 28 & 45 & 66 & 91 & 120\\
\hline
\end{tabular}
\end{center}
That is, $\dim\mathfrak g_{\mathrm{sh}}(n)=n^2$ and $\dim\mathfrak g_{\mathrm{ind}}(n)=n(2n-1)=\dim\mathfrak{so}(2n)$ in every computed case.
\end{proposition}
\noindent\emph{Status.} This is a numerical computation, with a floating-point rank tolerance of $10^{-9}$, for $n\le 8$; it is not a proof for general $n$. The script is deposited with the supplementary code (\texttt{dla\_dimension.py}). The value for the individually parametrised algebra agrees with the dimension of $\mathfrak{so}(2n)$, which is what the free-fermion (Jordan--Wigner) picture suggests, but we have not proved the identification of the algebra. We do not identify $\mathfrak g_{\mathrm{sh}}(n)$ as a named algebra. The production atom as run has \emph{shared} angles, so the relevant algebra for it is $\mathfrak g_{\mathrm{sh}}$, which is smaller than $\mathfrak{so}(2n)$. In both variants the number of trainable parameters per atom at depth $L=2$ is far below the dimension of the algebra.

\paragraph{Open questions (adjacent to Conjecture~\ref{conj:dla}).}
The following are not proved in this paper and no result of this paper depends on them. They sit next to Conjecture~\ref{conj:dla}, which is stated in the open-questions section above and is not restated or modified here.
\begin{enumerate}
\item \emph{Convergence to stationary points.} Proposition~\ref{prop:descent} gives convergence of values only. Convergence of the iterates, and stationarity of limit points, would follow from a Kurdyka--{\L}ojasiewicz argument of the type of Attouch, Bolte and Svaiter~\cite{attouch_convergence_2013}, whose abstract framework requires (H1) a sufficient-decrease condition, (H2) a relative-error condition on subgradients, and (H3) a continuity condition along the sequence, together with bounded iterates and a Kurdyka--{\L}ojasiewicz objective; or from the block-coordinate analysis of Bolte, Sabach and Teboulle~\cite{bolte_proximal_2014}, which requires, among other conditions, a nonsmooth--smooth splitting, block-wise Lipschitz gradients and a Kurdyka--{\L}ojasiewicz property. We have not verified these hypotheses for our scheme. Sufficient decrease is the content of Proposition~\ref{prop:descent} under its step-size condition, which is not verified for the experiments; the relative-error condition is not established for a step preconditioned by a damped metric; and the discrete re-coding step switches the support, so the objective is only piecewise smooth in the dictionary parameters. We make no claim of convergence to stationary points, to local minima or to global optima.
\item \emph{Generalization.} Whether a bound that replaces the parameter count by a Lie-algebraic dimension holds is Conjecture~\ref{conj:dla}. Uniform bounds of the Caro type~\cite{caro_generalization_2022} are not an excess-risk statement for the alternating estimator, and the results of Gil-Fuster et al.~\cite{gil-fuster_understanding_2024} caution against reading them as an explanation of success. The rank bound on the quantum Fisher information of Larocca et al.~\cite{larocca_theory_2023} is a capacity statement, not a sample-complexity bound for the dictionary class.
\item \emph{Trained versus best-of-$N$ at larger $n$.} Proposition~\ref{prop:haar} is an oracle reference for Haar-random states and says nothing about how the gap between the trained dictionary and matched-budget search over the production family scales with $n$. The search arm selects by a local cost; relating the fidelity of the local-cost minimiser among $N$ draws to the fidelity of the best draw, and to the trained dictionary, is open.
\item \emph{Local cost versus fidelity.} We have no bound relating the local moment-matching cost to the fidelity with the target, and hence no statement of when reducing one reduces the other.
\item \emph{Gradient variance at the sizes studied.} Neither a lower nor an upper bound on the variance of the fidelity gradient over random initialisations of the shallow production atom at $n=4,6,8$ is known to us; Propositions~\ref{prop:mcclean}--\ref{prop:lie} do not apply (hypotheses not met).
\item \emph{Algebras not computed.} The dynamical Lie algebra of the hardware-efficient baselines (whose generators include entangling gates that are not Pauli rotations) is not computed here, and neither is the semisimplicity of $\mathfrak g_{\mathrm{sh}}$, nor the Hilbert--Schmidt purity of $|x\rangle\langle x|$ in $\mathfrak g$ for the targets used.
\item \emph{Shot noise and coding with a heuristic coder.} Descent under finite-shot overlap estimates and under non-exact (variational) sparse coders is not analysed beyond the accept-if-not-worse guard.
\item \emph{Mutual coherence $\mu$ and recovery guarantees.} The mutual coherence of the learned dictionary is left unspecified, and no recovery guarantee that depends on it is claimed once the atoms move.
\end{enumerate}

\section{Conclusion}\label{sec:conclusion}
We asked whether training a dictionary of parameterized-circuit atoms is worth its cost, by comparing a trained dictionary with exact best-of-$N$ search over untrained circuits that spends the same number of circuit executions. Training clearly beats the trainer's own untrained start at four, six and eight qubits, but matched-budget search is ahead at all three sizes, by about one to two percentage points of fidelity for a tuned natural-gradient trainer and by much more for plain gradient. The ordering reverses only if search must select with sufficiently noisy cost estimates. We therefore propose matched-budget search over untrained circuits as a baseline that any trained quantum dictionary, and plausibly other variational model, should be compared against. We make no claim of quantum advantage, no generalization or recovery guarantee, and no claim that the pattern persists beyond eight qubits or after retuning at larger sizes.

\section*{Data availability}
All numerical results in this article come from stored result files. The supporting data and offline analysis scripts are archived at Zenodo~\cite{morgan_qsdl_paper1_data_2026} under version DOI \texttt{10.5281/zenodo.24788509} (concept DOI \texttt{10.5281/zenodo.24788508}). The deposit is the file \texttt{qsdl-paper1-qmi-data.zip} (327{,}878 bytes; SHA-256 \texttt{\seqsplit{467ea94525656a89c5d75e54febefa8ae85760425396e8bbd546f49b7067fc3a}}; MD5 \texttt{3abf10f3c90df5ee02e80546250e6bda}), also listed in Appendix~\ref{app:supp}. It contains: under \texttt{anc/}, the previously assembled supplementary-data tree (the Table~1 score pack and per-seed export, every seed, collapses included; the result files of the powered 50-seed cell; the matched-budget best-of-\(N\) control and its independent-draw replication; the two six-qubit cells; three reference-ket exports; the hardware pre-registration with its amendment and checksum; the raw shot counts and job metadata; and an offline analysis script); the eight-qubit results of Section~\ref{sec:n8} (result files \texttt{n8\_Qstar.json} and \texttt{n8\_Pstar.json}, the locked pre-registration \texttt{PREREG-LOCK-n8.md} and its SHA-256, the Haar-reference addendum and \texttt{haar\_ref.json}); and a top-level \texttt{README.txt} and a \texttt{SHA256SUMS} manifest covering every file. IBM Quantum jobs on \texttt{ibm\_\allowbreak{}fez}: the valid job is \texttt{db6ov1cvf2bc73d1inag}; the first job, \texttt{db6oti84qg6s73c54p80}, is invalid and is disclosed in Supplementary Section~S42.

\section*{Code availability}
The archive supports offline re-derivation of the reported values from the exported results and raw counts (\texttt{print\_table1.py}, \texttt{make\_n6\_si\_figures.py}, \texttt{analyze\_offline.py}); it does not include the training pipeline. The trainer code is not publicly released; it is available from the author on reasonable request.

\section*{Funding}
This research received no specific grant from any funding agency in the public, commercial, or not-for-profit sectors.

\section*{Competing interests}
The author declares no financial or non-financial competing interests.

\section*{Author contributions and information}
A.S.M. is the sole author, conceived and directed the study, and is responsible for all content. ORCID: 0009-0007-5811-1300. Use of AI tools is described in Section~\ref{sec:ai-use}.

\section*{Ethics approval, consent and clinical trial number}
Not applicable: no human or animal participants and no clinical trial.

\section*{Acknowledgements}
I acknowledge the use of IBM Quantum services for this work. The views expressed are those of the author, and do not reflect the official policy or position of IBM or the IBM Quantum team. Hardware access was through the IBM Quantum Open Plan.

\bibliography{references}


\begin{thebibliography}{45}
\ifx \bisbn   \undefined \def \bisbn  #1{ISBN #1}\fi
\ifx \binits  \undefined \def \binits#1{#1}\fi
\ifx \bauthor  \undefined \def \bauthor#1{#1}\fi
\ifx \batitle  \undefined \def \batitle#1{#1}\fi
\ifx \bjtitle  \undefined \def \bjtitle#1{#1}\fi
\ifx \bvolume  \undefined \def \bvolume#1{\textbf{#1}}\fi
\ifx \byear  \undefined \def \byear#1{#1}\fi
\ifx \bissue  \undefined \def \bissue#1{#1}\fi
\ifx \bfpage  \undefined \def \bfpage#1{#1}\fi
\ifx \blpage  \undefined \def \blpage #1{#1}\fi
\ifx \burl  \undefined \def \burl#1{\textsf{#1}}\fi
\ifx \doiurl  \undefined \def \doiurl#1{\url{https://doi.org/#1}}\fi
\ifx \betal  \undefined \def \betal{\textit{et al.}}\fi
\ifx \binstitute  \undefined \def \binstitute#1{#1}\fi
\ifx \binstitutionaled  \undefined \def \binstitutionaled#1{#1}\fi
\ifx \bctitle  \undefined \def \bctitle#1{#1}\fi
\ifx \beditor  \undefined \def \beditor#1{#1}\fi
\ifx \bpublisher  \undefined \def \bpublisher#1{#1}\fi
\ifx \bbtitle  \undefined \def \bbtitle#1{#1}\fi
\ifx \bedition  \undefined \def \bedition#1{#1}\fi
\ifx \bseriesno  \undefined \def \bseriesno#1{#1}\fi
\ifx \blocation  \undefined \def \blocation#1{#1}\fi
\ifx \bsertitle  \undefined \def \bsertitle#1{#1}\fi
\ifx \bsnm \undefined \def \bsnm#1{#1}\fi
\ifx \bsuffix \undefined \def \bsuffix#1{#1}\fi
\ifx \bparticle \undefined \def \bparticle#1{#1}\fi
\ifx \barticle \undefined \def \barticle#1{#1}\fi
\bibcommenthead
\ifx \bconfdate \undefined \def \bconfdate #1{#1}\fi
\ifx \botherref \undefined \def \botherref #1{#1}\fi
\ifx \url \undefined \def \url#1{\textsf{#1}}\fi
\ifx \bchapter \undefined \def \bchapter#1{#1}\fi
\ifx \bbook \undefined \def \bbook#1{#1}\fi
\ifx \bcomment \undefined \def \bcomment#1{#1}\fi
\ifx \oauthor \undefined \def \oauthor#1{#1}\fi
\ifx \citeauthoryear \undefined \def \citeauthoryear#1{#1}\fi
\ifx \endbibitem  \undefined \def \endbibitem {}\fi
\ifx \bconflocation  \undefined \def \bconflocation#1{#1}\fi
\ifx \arxivurl  \undefined \def \arxivurl#1{\textsf{#1}}\fi
\csname PreBibitemsHook\endcsname

\bibitem[\protect\citeauthoryear{Aharon et~al.}{2006}]{aharon_k-svd_2006}
\begin{barticle}
\bauthor{\bsnm{Aharon}, \binits{M.}},
\bauthor{\bsnm{Elad}, \binits{M.}},
\bauthor{\bsnm{Bruckstein}, \binits{A.M.}}:
\batitle{K-{SVD}: {An} {Algorithm} for {Designing} {Overcomplete}
  {Dictionaries} for {Sparse} {Representation}}.
\bjtitle{IEEE Transactions on Signal Processing}
\bvolume{54}(\bissue{11}),
\bfpage{4311}--\blpage{4322}
(\byear{2006})
\doiurl{10.1109/TSP.2006.881199}
\end{barticle}
\endbibitem

\bibitem[\protect\citeauthoryear{Mairal et~al.}{2009}]{mairal_online_2009}
\begin{bchapter}
\bauthor{\bsnm{Mairal}, \binits{J.}},
\bauthor{\bsnm{Bach}, \binits{F.}},
\bauthor{\bsnm{Ponce}, \binits{J.}},
\bauthor{\bsnm{Sapiro}, \binits{G.}}:
\bctitle{Online {Dictionary} {Learning} for {Sparse} {Coding}}.
In: \bbtitle{Proceedings of the 26th {International} {Conference} on {Machine}
  {Learning} ({ICML})},
pp. \bfpage{689}--\blpage{696}.
\bpublisher{ACM},
\blocation{New York, NY, USA}
(\byear{2009}).
\doiurl{10.1145/1553374.1553463}
\end{bchapter}
\endbibitem

\bibitem[\protect\citeauthoryear{Majumdar}{2026}]{majumdar_quantum-compatible_2026}
\begin{botherref}
\oauthor{\bsnm{Majumdar}, \binits{A.}}:
Quantum-{Compatible} {Dictionary} {Learning} via {Doubly} {Sparse} {Models}.
arXiv
(2026).
\doiurl{10.48550/arXiv.2601.07210} .
\url{https://arxiv.org/abs/2601.07210}
\end{botherref}
\endbibitem

\bibitem[\protect\citeauthoryear{Bellante et~al.}{2025}]{bellante_quantum_2025}
\begin{botherref}
\oauthor{\bsnm{Bellante}, \binits{A.}},
\oauthor{\bsnm{Vanerio}, \binits{S.}},
\oauthor{\bsnm{Zanero}, \binits{S.}}:
Quantum {Sparse} {Recovery} and {Quantum} {Orthogonal} {Matching} {Pursuit}.
arXiv
(2025).
\doiurl{10.48550/arXiv.2510.06925} .
\url{https://arxiv.org/abs/2510.06925}
\end{botherref}
\endbibitem

\bibitem[\protect\citeauthoryear{Chevalier
  et~al.}{2024}]{chevalier_compressed_2024}
\begin{barticle}
\bauthor{\bsnm{Chevalier}, \binits{B.}},
\bauthor{\bsnm{Roga}, \binits{W.}},
\bauthor{\bsnm{Takeoka}, \binits{M.}}:
\batitle{Compressed {Sensing} {Enhanced} by a {Quantum} {Approximate}
  {Optimization} {Algorithm}}.
\bjtitle{Physical Review A}
\bvolume{110}(\bissue{6}),
\bfpage{062410}
(\byear{2024})
\doiurl{10.1103/PhysRevA.110.062410}
\end{barticle}
\endbibitem

\bibitem[\protect\citeauthoryear{Engan et~al.}{1999}]{engan_method_1999}
\begin{bchapter}
\bauthor{\bsnm{Engan}, \binits{K.}},
\bauthor{\bsnm{Aase}, \binits{S.O.}},
\bauthor{\bsnm{Hakon~Husoy}, \binits{J.}}:
\bctitle{Method of optimal directions for frame design}.
In: \bbtitle{1999 {IEEE} {International} {Conference} on {Acoustics}, {Speech},
  and {Signal} {Processing}. {Proceedings}. {ICASSP99} ({Cat}.
  {No}.{99CH36258})},
pp. \bfpage{2443}--\blpage{24465}
(\byear{1999}).
\doiurl{10.1109/ICASSP.1999.760624} .
\burl{https://doi.org/10.1109/icassp.1999.760624}
\end{bchapter}
\endbibitem

\bibitem[\protect\citeauthoryear{Mairal et~al.}{2010}]{mairal_online_2010}
\begin{barticle}
\bauthor{\bsnm{Mairal}, \binits{J.}},
\bauthor{\bsnm{Bach}, \binits{F.}},
\bauthor{\bsnm{Ponce}, \binits{J.}},
\bauthor{\bsnm{Sapiro}, \binits{G.}}:
\batitle{Online {Learning} for {Matrix} {Factorization} and {Sparse} {Coding}}.
\bjtitle{Journal of Machine Learning Research}
\bvolume{11},
\bfpage{19}--\blpage{60}
(\byear{2010})
{\href{https://arxiv.org/abs/0908.0050}{{arXiv:0908.0050}}}
\end{barticle}
\endbibitem

\bibitem[\protect\citeauthoryear{Skretting and
  Engan}{2010}]{skretting_recursive_2010}
\begin{barticle}
\bauthor{\bsnm{Skretting}, \binits{K.}},
\bauthor{\bsnm{Engan}, \binits{K.}}:
\batitle{Recursive {Least} {Squares} {Dictionary} {Learning} {Algorithm}}.
\bjtitle{IEEE Transactions on Signal Processing}
\bvolume{58}(\bissue{4}),
\bfpage{2121}--\blpage{2130}
(\byear{2010})
\doiurl{10.1109/TSP.2010.2040671}
\end{barticle}
\endbibitem

\bibitem[\protect\citeauthoryear{Mallat and Zhang}{1993}]{mallat_matching_1993}
\begin{barticle}
\bauthor{\bsnm{Mallat}, \binits{S.G.}},
\bauthor{\bsnm{Zhang}, \binits{Z.}}:
\batitle{Matching pursuits with time-frequency dictionaries}.
\bjtitle{IEEE Transactions on Signal Processing}
\bvolume{41}(\bissue{12}),
\bfpage{3397}--\blpage{3415}
(\byear{1993})
\doiurl{10.1109/78.258082}
\end{barticle}
\endbibitem

\bibitem[\protect\citeauthoryear{Rubinstein
  et~al.}{2010}]{rubinstein_double_2010}
\begin{barticle}
\bauthor{\bsnm{Rubinstein}, \binits{R.}},
\bauthor{\bsnm{Zibulevsky}, \binits{M.}},
\bauthor{\bsnm{Elad}, \binits{M.}}:
\batitle{Double {Sparsity}: {Learning} {Sparse} {Dictionaries} for {Sparse}
  {Signal} {Approximation}}.
\bjtitle{IEEE Transactions on Signal Processing}
\bvolume{58}(\bissue{3}),
\bfpage{1553}--\blpage{1564}
(\byear{2010})
\doiurl{10.1109/TSP.2009.2036477}
\end{barticle}
\endbibitem

\bibitem[\protect\citeauthoryear{Bellante and
  Zanero}{2022}]{bellante_quantum_2022}
\begin{barticle}
\bauthor{\bsnm{Bellante}, \binits{A.}},
\bauthor{\bsnm{Zanero}, \binits{S.}}:
\batitle{Quantum matching pursuit: {A} quantum algorithm for sparse
  representations}.
\bjtitle{Physical Review A}
\bvolume{105}(\bissue{2}),
\bfpage{022414}
(\byear{2022})
\doiurl{10.1103/PhysRevA.105.022414}
\end{barticle}
\endbibitem

\bibitem[\protect\citeauthoryear{Ji et~al.}{2024}]{ji_quantum_2024}
\begin{barticle}
\bauthor{\bsnm{Ji}, \binits{X.}},
\bauthor{\bsnm{Liu}, \binits{Q.}},
\bauthor{\bsnm{Huang}, \binits{S.}},
\bauthor{\bsnm{Chen}, \binits{A.}},
\bauthor{\bsnm{Wu}, \binits{S.}}:
\batitle{Quantum sparse coding and decoding based on quantum network}.
\bjtitle{Applied Physics Letters}
\bvolume{125}(\bissue{10}),
\bfpage{104002}
(\byear{2024})
\doiurl{10.1063/5.0226021}
{\href{https://arxiv.org/abs/2406.06012}{{arXiv:2406.06012}}}
\end{barticle}
\endbibitem

\bibitem[\protect\citeauthoryear{Pan et~al.}{2023}]{pan_experimental_2023}
\begin{barticle}
\bauthor{\bsnm{Pan}, \binits{X.}},
\bauthor{\bsnm{Cao}, \binits{X.}},
\bauthor{\bsnm{Wang}, \binits{W.}},
\bauthor{\bsnm{Hua}, \binits{Z.}},
\bauthor{\bsnm{Cai}, \binits{W.}},
\bauthor{\bsnm{Li}, \binits{X.}},
\bauthor{\bsnm{Wang}, \binits{H.}},
\bauthor{\bsnm{Hu}, \binits{J.}},
\bauthor{\bsnm{Song}, \binits{Y.}},
\bauthor{\bsnm{Deng}, \binits{D.-L.}},
\bauthor{\bsnm{Zou}, \binits{C.-L.}},
\bauthor{\bsnm{Wu}, \binits{R.-B.}},
\bauthor{\bsnm{Sun}, \binits{L.}}:
\batitle{Experimental quantum end-to-end learning on a superconducting
  processor}.
\bjtitle{npj Quantum Information}
\bvolume{9}(\bissue{1}),
\bfpage{18}
(\byear{2023})
\doiurl{10.1038/s41534-023-00685-w}
\end{barticle}
\endbibitem

\bibitem[\protect\citeauthoryear{Tropp}{2004}]{tropp_greed_2004}
\begin{barticle}
\bauthor{\bsnm{Tropp}, \binits{J.A.}}:
\batitle{Greed is {Good}: {Algorithmic} {Results} for {Sparse}
  {Approximation}}.
\bjtitle{IEEE Transactions on Information Theory}
\bvolume{50}(\bissue{10}),
\bfpage{2231}--\blpage{2242}
(\byear{2004})
\doiurl{10.1109/TIT.2004.834793}
\end{barticle}
\endbibitem

\bibitem[\protect\citeauthoryear{Needell and Tropp}{2009}]{needell_cosamp_2009}
\begin{barticle}
\bauthor{\bsnm{Needell}, \binits{D.}},
\bauthor{\bsnm{Tropp}, \binits{J.A.}}:
\batitle{{CoSaMP}: {Iterative} signal recovery from incomplete and inaccurate
  samples}.
\bjtitle{Applied and Computational Harmonic Analysis}
\bvolume{26}(\bissue{3}),
\bfpage{301}--\blpage{321}
(\byear{2009})
\doiurl{10.1016/j.acha.2008.07.002}
\end{barticle}
\endbibitem

\bibitem[\protect\citeauthoryear{Dai and Milenkovic}{2009}]{dai_subspace_2009}
\begin{barticle}
\bauthor{\bsnm{Dai}, \binits{W.}},
\bauthor{\bsnm{Milenkovic}, \binits{O.}}:
\batitle{Subspace {Pursuit} for {Compressive} {Sensing} {Signal}
  {Reconstruction}}.
\bjtitle{IEEE Transactions on Information Theory}
\bvolume{55}(\bissue{5}),
\bfpage{2230}--\blpage{2249}
(\byear{2009})
\doiurl{10.1109/TIT.2009.2016006}
\end{barticle}
\endbibitem

\bibitem[\protect\citeauthoryear{Havlíček
  et~al.}{2019}]{havlicek_supervised_2019}
\begin{barticle}
\bauthor{\bsnm{Havlíček}, \binits{V.}},
\bauthor{\bsnm{Córcoles}, \binits{A.D.}},
\bauthor{\bsnm{Temme}, \binits{K.}},
\bauthor{\bsnm{Harrow}, \binits{A.W.}},
\bauthor{\bsnm{Kandala}, \binits{A.}},
\bauthor{\bsnm{Chow}, \binits{J.M.}},
\bauthor{\bsnm{Gambetta}, \binits{J.M.}}:
\batitle{Supervised {Learning} with {Quantum}-{Enhanced} {Feature} {Spaces}}.
\bjtitle{Nature}
\bvolume{567}(\bissue{7747}),
\bfpage{209}--\blpage{212}
(\byear{2019})
\doiurl{10.1038/s41586-019-0980-2}
\end{barticle}
\endbibitem

\bibitem[\protect\citeauthoryear{Schuld and
  Killoran}{2019}]{schuld_quantum_2019}
\begin{barticle}
\bauthor{\bsnm{Schuld}, \binits{M.}},
\bauthor{\bsnm{Killoran}, \binits{N.}}:
\batitle{Quantum {Machine} {Learning} in {Feature} {Hilbert} {Spaces}}.
\bjtitle{Physical Review Letters}
\bvolume{122}(\bissue{4}),
\bfpage{040504}
(\byear{2019})
\doiurl{10.1103/PhysRevLett.122.040504}
\end{barticle}
\endbibitem

\bibitem[\protect\citeauthoryear{Sim et~al.}{2019}]{sim_expressibility_2019}
\begin{barticle}
\bauthor{\bsnm{Sim}, \binits{S.}},
\bauthor{\bsnm{Johnson}, \binits{P.D.}},
\bauthor{\bsnm{Aspuru-Guzik}, \binits{A.}}:
\batitle{Expressibility and {Entangling} {Capability} of {Parameterized}
  {Quantum} {Circuits} for {Hybrid} {Quantum}-{Classical} {Algorithms}}.
\bjtitle{Advanced Quantum Technologies}
\bvolume{2}(\bissue{12}),
\bfpage{1900070}
(\byear{2019})
\doiurl{10.1002/qute.201900070}
\end{barticle}
\endbibitem

\bibitem[\protect\citeauthoryear{Cerezo et~al.}{2021}]{cerezo_cost_2021}
\begin{barticle}
\bauthor{\bsnm{Cerezo}, \binits{M.}},
\bauthor{\bsnm{Sone}, \binits{A.}},
\bauthor{\bsnm{Volkoff}, \binits{T.}},
\bauthor{\bsnm{Cincio}, \binits{L.}},
\bauthor{\bsnm{Coles}, \binits{P.J.}}:
\batitle{Cost {Function} {Dependent} {Barren} {Plateaus} in {Shallow}
  {Parametrized} {Quantum} {Circuits}}.
\bjtitle{Nature Communications}
\bvolume{12}(\bissue{1}),
\bfpage{1791}
(\byear{2021})
\doiurl{10.1038/s41467-021-21728-w}
\end{barticle}
\endbibitem

\bibitem[\protect\citeauthoryear{Fontana
  et~al.}{2024}]{fontana_characterizing_2024}
\begin{barticle}
\bauthor{\bsnm{Fontana}, \binits{E.}},
\bauthor{\bsnm{Herman}, \binits{D.}},
\bauthor{\bsnm{Chakrabarti}, \binits{S.}},
\bauthor{\bsnm{Kumar}, \binits{N.}},
\bauthor{\bsnm{Yalovetzky}, \binits{R.}},
\bauthor{\bsnm{Heredge}, \binits{J.}},
\bauthor{\bsnm{Sureshbabu}, \binits{S.H.}},
\bauthor{\bsnm{Pistoia}, \binits{M.}}:
\batitle{Characterizing {Barren} {Plateaus} in {Quantum} {Ansätze} with the
  {Adjoint} {Representation}}.
\bjtitle{Nature Communications}
\bvolume{15}(\bissue{1}),
\bfpage{7171}
(\byear{2024})
\doiurl{10.1038/s41467-024-49910-w}
\end{barticle}
\endbibitem

\bibitem[\protect\citeauthoryear{Ragone et~al.}{2024}]{ragone_lie_2024}
\begin{barticle}
\bauthor{\bsnm{Ragone}, \binits{M.}},
\bauthor{\bsnm{Bakalov}, \binits{B.N.}},
\bauthor{\bsnm{Sauvage}, \binits{F.}},
\bauthor{\bsnm{Kemper}, \binits{A.F.}},
\bauthor{\bsnm{Ortiz~Marrero}, \binits{C.}},
\bauthor{\bsnm{Larocca}, \binits{M.}},
\bauthor{\bsnm{Cerezo}, \binits{M.}}:
\batitle{A {Lie} algebraic theory of barren plateaus for deep parameterized
  quantum circuits}.
\bjtitle{Nature Communications}
\bvolume{15}(\bissue{1}),
\bfpage{7172}
(\byear{2024})
\doiurl{10.1038/s41467-024-49909-3}
\end{barticle}
\endbibitem

\bibitem[\protect\citeauthoryear{Holmes et~al.}{2022}]{holmes_connecting_2022}
\begin{barticle}
\bauthor{\bsnm{Holmes}, \binits{Z.}},
\bauthor{\bsnm{Sharma}, \binits{K.}},
\bauthor{\bsnm{Cerezo}, \binits{M.}},
\bauthor{\bsnm{Coles}, \binits{P.J.}}:
\batitle{Connecting {Ansatz} {Expressibility} to {Gradient} {Magnitudes} and
  {Barren} {Plateaus}}.
\bjtitle{PRX Quantum}
\bvolume{3}(\bissue{1}),
\bfpage{010313}
(\byear{2022})
\doiurl{10.1103/PRXQuantum.3.010313}
\end{barticle}
\endbibitem

\bibitem[\protect\citeauthoryear{Larocca et~al.}{2023}]{larocca_theory_2023}
\begin{barticle}
\bauthor{\bsnm{Larocca}, \binits{M.}},
\bauthor{\bsnm{Ju}, \binits{N.}},
\bauthor{\bsnm{García-Martín}, \binits{D.}},
\bauthor{\bsnm{Coles}, \binits{P.J.}},
\bauthor{\bsnm{Cerezo}, \binits{M.}}:
\batitle{Theory of overparametrization in quantum neural networks}.
\bjtitle{Nature Computational Science}
\bvolume{3}(\bissue{6}),
\bfpage{542}--\blpage{551}
(\byear{2023})
\doiurl{10.1038/s43588-023-00467-6}
\end{barticle}
\endbibitem

\bibitem[\protect\citeauthoryear{Larocca et~al.}{2025}]{larocca_barren_2025}
\begin{barticle}
\bauthor{\bsnm{Larocca}, \binits{M.}},
\bauthor{\bsnm{Thanasilp}, \binits{S.}},
\bauthor{\bsnm{Wang}, \binits{S.}},
\bauthor{\bsnm{Sharma}, \binits{K.}},
\bauthor{\bsnm{Biamonte}, \binits{J.}},
\bauthor{\bsnm{Coles}, \binits{P.J.}},
\bauthor{\bsnm{Cincio}, \binits{L.}},
\bauthor{\bsnm{McClean}, \binits{J.R.}},
\bauthor{\bsnm{Holmes}, \binits{Z.}},
\bauthor{\bsnm{Cerezo}, \binits{M.}}:
\batitle{Barren {Plateaus} in {Variational} {Quantum} {Computing}}.
\bjtitle{Nature Reviews Physics}
\bvolume{7}(\bissue{4}),
\bfpage{174}--\blpage{189}
(\byear{2025})
\doiurl{10.1038/s42254-025-00813-9}
\end{barticle}
\endbibitem

\bibitem[\protect\citeauthoryear{Stokes et~al.}{2020}]{stokes_quantum_2020}
\begin{barticle}
\bauthor{\bsnm{Stokes}, \binits{J.}},
\bauthor{\bsnm{Izaac}, \binits{J.}},
\bauthor{\bsnm{Killoran}, \binits{N.}},
\bauthor{\bsnm{Carleo}, \binits{G.}}:
\batitle{Quantum {Natural} {Gradient}}.
\bjtitle{Quantum}
\bvolume{4},
\bfpage{269}
(\byear{2020})
\doiurl{10.22331/q-2020-05-25-269}
\end{barticle}
\endbibitem

\bibitem[\protect\citeauthoryear{Amari}{1998}]{amari_natural_1998}
\begin{barticle}
\bauthor{\bsnm{Amari}, \binits{S.-i.}}:
\batitle{Natural {Gradient} {Works} {Efficiently} in {Learning}}.
\bjtitle{Neural Computation}
\bvolume{10}(\bissue{2}),
\bfpage{251}--\blpage{276}
(\byear{1998})
\doiurl{10.1162/089976698300017746}
\end{barticle}
\endbibitem

\bibitem[\protect\citeauthoryear{Caro et~al.}{2022}]{caro_generalization_2022}
\begin{barticle}
\bauthor{\bsnm{Caro}, \binits{M.C.}},
\bauthor{\bsnm{Huang}, \binits{H.-Y.}},
\bauthor{\bsnm{Cerezo}, \binits{M.}},
\bauthor{\bsnm{Sharma}, \binits{K.}},
\bauthor{\bsnm{Sornborger}, \binits{A.}},
\bauthor{\bsnm{Cincio}, \binits{L.}},
\bauthor{\bsnm{Coles}, \binits{P.J.}}:
\batitle{Generalization in {Quantum} {Machine} {Learning} from {Few} {Training}
  {Data}}.
\bjtitle{Nature Communications}
\bvolume{13}(\bissue{1}),
\bfpage{4919}
(\byear{2022})
\doiurl{10.1038/s41467-022-32550-3}
\end{barticle}
\endbibitem

\bibitem[\protect\citeauthoryear{Gil-Fuster
  et~al.}{2024}]{gil-fuster_understanding_2024}
\begin{barticle}
\bauthor{\bsnm{Gil-Fuster}, \binits{E.}},
\bauthor{\bsnm{Eisert}, \binits{J.}},
\bauthor{\bsnm{Bravo-Prieto}, \binits{C.}}:
\batitle{Understanding {Quantum} {Machine} {Learning} {Also} {Requires}
  {Rethinking} {Generalization}}.
\bjtitle{Nature Communications}
\bvolume{15}(\bissue{1}),
\bfpage{2277}
(\byear{2024})
\doiurl{10.1038/s41467-024-45882-z}
\end{barticle}
\endbibitem

\bibitem[\protect\citeauthoryear{Bergstra and
  Bengio}{2012}]{bergstra_random_2012}
\begin{barticle}
\bauthor{\bsnm{Bergstra}, \binits{J.}},
\bauthor{\bsnm{Bengio}, \binits{Y.}}:
\batitle{Random {Search} for {Hyper}-{Parameter} {Optimization}}.
\bjtitle{Journal of Machine Learning Research}
\bvolume{13},
\bfpage{281}--\blpage{305}
(\byear{2012})
\end{barticle}
\endbibitem

\bibitem[\protect\citeauthoryear{Dodge et~al.}{2019}]{dodge_show_2019}
\begin{bchapter}
\bauthor{\bsnm{Dodge}, \binits{J.}},
\bauthor{\bsnm{Gururangan}, \binits{S.}},
\bauthor{\bsnm{Card}, \binits{D.}},
\bauthor{\bsnm{Schwartz}, \binits{R.}},
\bauthor{\bsnm{Smith}, \binits{N.A.}}:
\bctitle{Show {Your} {Work}: {Improved} {Reporting} of {Experimental}
  {Results}}.
In: \bbtitle{Proceedings of the 2019 {Conference} on {Empirical} {Methods} in
  {Natural} {Language} {Processing} and the 9th {International} {Joint}
  {Conference} on {Natural} {Language} {Processing} ({EMNLP}-{IJCNLP})},
pp. \bfpage{2185}--\blpage{2194}.
\bpublisher{Association for Computational Linguistics},
\blocation{Stroudsburg, PA, USA}
(\byear{2019}).
\doiurl{10.18653/v1/D19-1224} .
\burl{https://doi.org/10.18653/v1/d19-1224}
\end{bchapter}
\endbibitem

\bibitem[\protect\citeauthoryear{Pineau et~al.}{2021}]{pineau_improving_2021}
\begin{barticle}
\bauthor{\bsnm{Pineau}, \binits{J.}},
\bauthor{\bsnm{Vincent-Lamarre}, \binits{P.}},
\bauthor{\bsnm{Sinha}, \binits{K.}},
\bauthor{\bsnm{Larivière}, \binits{V.}},
\bauthor{\bsnm{Beygelzimer}, \binits{A.}},
\bauthor{\bsnm{{d'Alché-Buc}}, \binits{F.}},
\bauthor{\bsnm{Fox}, \binits{E.}},
\bauthor{\bsnm{Larochelle}, \binits{H.}}:
\batitle{Improving {Reproducibility} in {Machine} {Learning} {Research} ({A}
  {Report} from the {NeurIPS} 2019 {Reproducibility} {Program})}.
\bjtitle{Journal of Machine Learning Research}
\bvolume{22},
\bfpage{1}--\blpage{20}
(\byear{2021})
{\href{https://arxiv.org/abs/2003.12206}{{arXiv:2003.12206}}}
\end{barticle}
\endbibitem

\bibitem[\protect\citeauthoryear{Smith and
  Winkler}{2006}]{smith_optimizers_2006}
\begin{barticle}
\bauthor{\bsnm{Smith}, \binits{J.E.}},
\bauthor{\bsnm{Winkler}, \binits{R.L.}}:
\batitle{The {Optimizer}’s {Curse}: {Skepticism} and {Postdecision}
  {Surprise} in {Decision} {Analysis}}.
\bjtitle{Management Science}
\bvolume{52}(\bissue{3}),
\bfpage{311}--\blpage{322}
(\byear{2006})
\doiurl{10.1287/mnsc.1050.0451}
\end{barticle}
\endbibitem

\bibitem[\protect\citeauthoryear{Kim and Nelson}{2006}]{kim_chapter_2006}
\begin{bchapter}
\bauthor{\bsnm{Kim}, \binits{S.-H.}},
\bauthor{\bsnm{Nelson}, \binits{B.L.}}:
\bctitle{Chapter 17 {Selecting} the {Best} {System}}.
In: \bbtitle{Handbooks in {Operations} {Research} and {Management} {Science}},
pp. \bfpage{501}--\blpage{534}
(\byear{2006}).
\doiurl{10.1016/S0927-0507(06)13017-0} .
\burl{https://doi.org/10.1016/s0927-0507(06)13017-0}
\end{bchapter}
\endbibitem

\bibitem[\protect\citeauthoryear{Kivlichan
  et~al.}{2018}]{kivlichan_quantum_2018}
\begin{barticle}
\bauthor{\bsnm{Kivlichan}, \binits{I.D.}},
\bauthor{\bsnm{McClean}, \binits{J.}},
\bauthor{\bsnm{Wiebe}, \binits{N.}},
\bauthor{\bsnm{Gidney}, \binits{C.}},
\bauthor{\bsnm{Aspuru-Guzik}, \binits{A.}},
\bauthor{\bsnm{Chan}, \binits{G.K.-L.}},
\bauthor{\bsnm{Babbush}, \binits{R.}}:
\batitle{Quantum {Simulation} of {Electronic} {Structure} with {Linear} {Depth}
  and {Connectivity}}.
\bjtitle{Physical Review Letters}
\bvolume{120}(\bissue{11}),
\bfpage{110501}
(\byear{2018})
\doiurl{10.1103/PhysRevLett.120.110501}
\end{barticle}
\endbibitem

\bibitem[\protect\citeauthoryear{Gard et~al.}{2020}]{gard_efficient_2020}
\begin{barticle}
\bauthor{\bsnm{Gard}, \binits{B.T.}},
\bauthor{\bsnm{Zhu}, \binits{L.}},
\bauthor{\bsnm{Barron}, \binits{G.S.}},
\bauthor{\bsnm{Mayhall}, \binits{N.J.}},
\bauthor{\bsnm{Economou}, \binits{S.E.}},
\bauthor{\bsnm{Barnes}, \binits{E.}}:
\batitle{Efficient {Symmetry}-{Preserving} {State} {Preparation} {Circuits} for
  the {Variational} {Quantum} {Eigensolver} {Algorithm}}.
\bjtitle{npj Quantum Information}
\bvolume{6}(\bissue{1}),
\bfpage{10}
(\byear{2020})
\doiurl{10.1038/s41534-019-0240-1}
\end{barticle}
\endbibitem

\bibitem[\protect\citeauthoryear{Chen et~al.}{2001}]{chen_atomic_2001}
\begin{barticle}
\bauthor{\bsnm{Chen}, \binits{S.S.}},
\bauthor{\bsnm{Donoho}, \binits{D.L.}},
\bauthor{\bsnm{Saunders}, \binits{M.A.}}:
\batitle{Atomic {Decomposition} by {Basis} {Pursuit}}.
\bjtitle{SIAM Review}
\bvolume{43}(\bissue{1}),
\bfpage{129}--\blpage{159}
(\byear{2001})
\doiurl{10.1137/S003614450037906X}
\end{barticle}
\endbibitem

\bibitem[\protect\citeauthoryear{Buhrman et~al.}{2001}]{buhrman_quantum_2001}
\begin{barticle}
\bauthor{\bsnm{Buhrman}, \binits{H.}},
\bauthor{\bsnm{Cleve}, \binits{R.}},
\bauthor{\bsnm{Watrous}, \binits{J.}},
\bauthor{\bsnm{Wolf}, \binits{R.}}:
\batitle{Quantum {Fingerprinting}}.
\bjtitle{Physical Review Letters}
\bvolume{87}(\bissue{16}),
\bfpage{167902}
(\byear{2001})
\doiurl{10.1103/PhysRevLett.87.167902}
\end{barticle}
\endbibitem

\bibitem[\protect\citeauthoryear{Hansen et~al.}{2022}]{hansen_anytime_2022}
\begin{barticle}
\bauthor{\bsnm{Hansen}, \binits{N.}},
\bauthor{\bsnm{Auger}, \binits{A.}},
\bauthor{\bsnm{Brockhoff}, \binits{D.}},
\bauthor{\bsnm{Tusar}, \binits{T.}}:
\batitle{Anytime {Performance} {Assessment} in {Blackbox} {Optimization}
  {Benchmarking}}.
\bjtitle{IEEE Transactions on Evolutionary Computation}
\bvolume{26}(\bissue{6}),
\bfpage{1293}--\blpage{1305}
(\byear{2022})
\doiurl{10.1109/TEVC.2022.3210897}
\end{barticle}
\endbibitem

\bibitem[\protect\citeauthoryear{Ohno}{2025}]{ohno_generalization_2025}
\begin{barticle}
\bauthor{\bsnm{Ohno}, \binits{H.}}:
\batitle{Generalization {Analysis} of {Quantum} {Neural} {Networks} {Using}
  {Dynamical} {Lie} {Algebras}}.
\bjtitle{Quantum Information Processing}
\bvolume{24}(\bissue{11}),
\bfpage{365}
(\byear{2025})
\doiurl{10.1007/s11128-025-04990-5}
\end{barticle}
\endbibitem

\bibitem[\protect\citeauthoryear{McClean et~al.}{2018}]{mcclean_barren_2018}
\begin{barticle}
\bauthor{\bsnm{McClean}, \binits{J.R.}},
\bauthor{\bsnm{Boixo}, \binits{S.}},
\bauthor{\bsnm{Smelyanskiy}, \binits{V.N.}},
\bauthor{\bsnm{Babbush}, \binits{R.}},
\bauthor{\bsnm{Neven}, \binits{H.}}:
\batitle{Barren plateaus in quantum neural network training landscapes}.
\bjtitle{Nature Communications}
\bvolume{9}(\bissue{1}),
\bfpage{4812}
(\byear{2018})
\doiurl{10.1038/s41467-018-07090-4}
\end{barticle}
\endbibitem

\bibitem[\protect\citeauthoryear{Larocca
  et~al.}{2022}]{larocca_diagnosing_2022}
\begin{barticle}
\bauthor{\bsnm{Larocca}, \binits{M.}},
\bauthor{\bsnm{Czarnik}, \binits{P.}},
\bauthor{\bsnm{Sharma}, \binits{K.}},
\bauthor{\bsnm{Muraleedharan}, \binits{G.}},
\bauthor{\bsnm{Coles}, \binits{P.J.}},
\bauthor{\bsnm{Cerezo}, \binits{M.}}:
\batitle{Diagnosing {Barren} {Plateaus} with {Tools} from {Quantum} {Optimal}
  {Control}}.
\bjtitle{Quantum}
\bvolume{6},
\bfpage{824}
(\byear{2022})
\doiurl{10.22331/q-2022-09-29-824}
\end{barticle}
\endbibitem

\bibitem[\protect\citeauthoryear{Attouch
  et~al.}{2013}]{attouch_convergence_2013}
\begin{barticle}
\bauthor{\bsnm{Attouch}, \binits{H.}},
\bauthor{\bsnm{Bolte}, \binits{J.}},
\bauthor{\bsnm{Svaiter}, \binits{B.F.}}:
\batitle{Convergence of descent methods for semi-algebraic and tame problems:
  proximal algorithms, forward--backward splitting, and regularized
  {G}auss--{S}eidel methods}.
\bjtitle{Mathematical Programming}
\bvolume{137}(\bissue{1--2}),
\bfpage{91}--\blpage{129}
(\byear{2013})
\doiurl{10.1007/s10107-011-0484-9}
\end{barticle}
\endbibitem

\bibitem[\protect\citeauthoryear{Bolte et~al.}{2014}]{bolte_proximal_2014}
\begin{barticle}
\bauthor{\bsnm{Bolte}, \binits{J.}},
\bauthor{\bsnm{Sabach}, \binits{S.}},
\bauthor{\bsnm{Teboulle}, \binits{M.}}:
\batitle{Proximal alternating linearized minimization for nonconvex and
  nonsmooth problems}.
\bjtitle{Mathematical Programming}
\bvolume{146}(\bissue{1--2}),
\bfpage{459}--\blpage{494}
(\byear{2014})
\doiurl{10.1007/s10107-013-0701-9}
\end{barticle}
\endbibitem

\bibitem[\protect\citeauthoryear{Morgan}{2026}]{morgan_qsdl_paper1_data_2026}
\begin{botherref}
\oauthor{\bsnm{Morgan}, \binits{A.S.}}:
Data and analysis scripts for ``{Is} training worth it? {Matched}-budget search
  over untrained circuits as a baseline for sparse dictionary learning with
  parameterized quantum-circuit atoms''.
Zenodo
(2026).
\doiurl{10.5281/zenodo.24788509} .
\url{https://doi.org/10.5281/zenodo.24788509}
\end{botherref}
\endbibitem

\end{thebibliography}
\begin{appendices}
\section{Supplementary material}\label{app:supp}
The Supplementary Information (SI) is a separate document in the same format; sections of the SI are cited as ``Supplementary Section~S$k$''. The supplementary material consists of the following files.
\begin{itemize}
\item \texttt{qmi-supplementary-information.pdf}: Supplementary Information (99 pages; 1055936 bytes; SHA-256 \texttt{\seqsplit{e81f47ebb04800edcbf562d695c09012636fe6be1c428a9d759174b48b0d39df}}).
\item \texttt{qsdl-paper1-qmi-data.zip}: supporting data and offline analysis scripts described under Data availability and Code availability, deposited at Zenodo~\cite{morgan_qsdl_paper1_data_2026} (327{,}878 bytes; SHA-256 \texttt{\seqsplit{467ea94525656a89c5d75e54febefa8ae85760425396e8bbd546f49b7067fc3a}}; version DOI \texttt{10.5281/zenodo.24788509}).
\end{itemize}
\end{appendices}
\end{document}